\documentclass[a4paper,12pt]{article}
\pdfoutput=1
\usepackage{jheppub}
\usepackage{slashed}
\usepackage[dvipsnames,table]{xcolor}
\usepackage{hyperref}
\usepackage{xspace}
\usepackage[tight]{subfigure}
\usepackage{amsmath}
\usepackage{amssymb}
\usepackage{amsfonts}
\usepackage{mathrsfs}
\usepackage{bbold}
\usepackage{comment}
\usepackage{afterpage}
\usepackage{verbatim}
\usepackage{booktabs}
\usepackage{array}
\usepackage[title,titletoc]{appendix}
\usepackage{tabularx}
\usepackage{physics}
\usepackage{float} 

\title{Simultaneous PDF and Fragmentation Function Grids at NNLO in QCD}
\author[a]{Terry Generet,}
\author[b,c]{Rene Poncelet,}
\author[d]{Saimeng Zhou}
\affiliation[a]{Cavendish Laboratory, University of Cambridge, Cambridge CB3 0HE, UK}
\affiliation[b]{Theoretical Physics Department, CERN, 1211 Geneva 23, Switzerland}
\affiliation[c]{Institute of Nuclear Physics, ul. Radzikowskiego 152, 31--342 Krakow, Poland}
\affiliation[d]{Institut f\"ur Theoretische Teilchenphysik und Kosmologie, RWTH Aachen University,\\D-52056 Aachen, Germany}
\emailAdd{terry.generet@rwth-aachen.de, rene.poncelet@cern.ch, saimeng.zhou@rwth-aachen.de}

\abstract{
The production of identified hadrons at hadron colliders provides a powerful probe of both initial-state parton distribution functions (PDFs) and final-state fragmentation functions (FFs).
Incorporating such data into global analyses at next-to-next-to-leading order (NNLO) in QCD requires fast interpolation grids that factorize PDFs and FFs simultaneously.
In this work, we present a general interface between the NNLO QCD sector-improved residue subtraction framework \textsc{Stripper} and the \textsc{PineAPPL} interpolation library, enabling simultaneous variations of PDFs, FFs, $\alpha_s$, and unphysical scales.
As a first phenomenological application, we generate and publicly release grids for associated $W^\pm D^{(*)\mp}$ production at the LHC at $\sqrt{s}=13\,\mathrm{TeV}$.
Using these grids, we investigate the dependence of the fiducial cross sections, charge ratios $R_c$, and differential distributions on PDFs, $\alpha_s$, and FFs, and perform a simultaneous Hessian profiling of PDFs and charm FFs.
}


\preprint{Cavendish-HEP-26/05, CERN-TH-2026-331, IFJPAN-IV-2026-29, TTK-26-45}

\begin{document}
\strut\hfill
\maketitle

\section{Introduction}\label{sec:intro}

The production of identified hadrons at high energies is a standard candle of Quantum Chromodynamics (QCD), testing both perturbative collinear dynamics and non-perturbative hadronization effects.
In perturbative QCD, these processes are described within the collinear factorization framework~\cite{Collins:1989gx}, which enables systematically improvable predictions by absorbing non-perturbative long-distance effects into universal fragmentation functions (FFs)~\cite{Berman:1971xz}.
Identified hadron production has been measured across a wide range of collider environments: in single-inclusive annihilation (SIA) at lepton-lepton colliders, in semi-inclusive deep-inelastic scattering (SIDIS) at lepton-hadron colliders, and in inclusive hadron production at hadron-hadron colliders.\footnote{See Ref.~\cite{Metz:2016swz} and chapter 19 in Ref.~\cite{ParticleDataGroup:2026mpi} for a review of theoretical and experimental fragmentation results.}


Historically, non-perturbative FFs have been determined primarily from experimentally clean SIA and SIDIS measurements (see, e.g., Refs.~\cite{deFlorian:2007aj, Bertone:2017tyb, Khalek:2021gxf, Gao:2024nkz, Soleymaninia:2017xhc, Salajegheh:2019nea}) and subsequently used to predict inclusive hadron production in the more complex hadron-hadron collider environment.
However, given the vast, high-precision datasets already collected at the LHC, together with the expected precision SIDIS measurements at the future Electron-Ion Collider (EIC), incorporating hadron-collider observables directly into global FF determinations promises substantial complementary constraints on both flavor separation and gluon fragmentation.

Much like the determination of initial-state parton distribution functions (PDFs), modern global FF analyses rely on two essential ingredients.
First, they require sufficiently precise and accurate perturbative QCD predictions for the relevant observables.
Such calculations have now been achieved through next-to-next-to-leading order (NNLO) in QCD for SIA~\cite{Rijken:1996vr, Rijken:1996ns, Rijken:1996npa, Mitov:2006wy, Blumlein:2006rr}, SIDIS~\cite{Goyal:2023zdi, Bonino:2024qbh, Bonino:2024wgg, Goyal:2024tmo, Ahmed:2024owh, Goyal:2024emo, Bonino:2025tnf, Bonino:2025qta, Goyal:2025bzf, Bonino:2025bqa, Goyal:2025qyu}, and hadron-hadron collisions~\cite{Czakon:2021ohs, Czakon:2022pyz, Bonino:2024adk, Czakon:2024tjr, Czakon:2025yti, Generet:2025bqx, Fiore:2026pot}.
Second, these theoretical predictions must be evaluated rapidly enough to be recomputed many times during a global fit.
While the kinematically simpler cases of SIA and SIDIS can be expressed in terms of analytic coefficient functions that allow fast evaluation, fully differential NNLO calculations based on Monte Carlo subtraction frameworks are far too computationally expensive to be run inside a fitting loop.

This computational bottleneck can be overcome by constructing fast interpolation grids that factorize the dependence on the non-perturbative functions, the strong coupling $\alpha_s$, and the renormalization, factorization, and fragmentation scales.
Early implementations such as \textsc{fastNLO}~\cite{Kluge:2006xs, Wobisch:2011ij, Britzger:2012bs} and \textsc{APPLgrid}~\cite{Carli:2010rw} have been widely used for PDF fits, including NNLO interfaces with \textsc{Stripper} for top-quark pair production~\cite{Czakon:2017dip} and with \textsc{NNLOJET} for jet production~\cite{Britzger:2022lbf}, but they are restricted to at most two initial-state PDFs and pure QCD corrections.
More recently, \textsc{PineAPPL}~\cite{Carrazza:2020gss, Jezo:2026adf} lifted these restrictions by supporting an arbitrary number of PDF and FF convolutions alongside arbitrary powers of the strong and electroweak couplings, with NNLO interfaces already developed for \textsc{Matrix} (\textsc{Matrix Hawaii})~\cite{Devoto:2025cuf} and \textsc{NNLOJET}~\cite{Cruz-Martinez:2025ffa}. The production of fast interpolation grids for NNLO predictions for identified hadron production at hadron colliders that interpolate initial-state
PDFs and final-state FFs concurrently has since been conceptually possible. Very recently, \textsc{PineAPPL} grids that interpolate FFs for a fixed PDF set were used with \textsc{NNLOJET} for an NNLO prediction of $Z$-tagged identified hadron production at the LHC~\cite{Fiore:2026afp}. However, so far, no NNLO cross section code has been extended to support the production of simultaneous PDF and FF interpolation grids for arbitrary final-state observables. 
A simultaneous determination of PDFs, $\alpha_s$, and FFs from the inclusion of hadron-collider identified-hadron production data in global analyses has therefore remained out of reach.

The central goal of this work is to close this gap by presenting an interface between the NNLO QCD sector-improved residue subtraction scheme, implemented in the \textsc{Stripper} framework~\cite{Czakon:2010td, Czakon:2014oma, Czakon:2019tmo} and its extension to identified hadron fragmentation~\cite{Czakon:2021ohs, Czakon:2022pyz, Czakon:2024tjr, Czakon:2025yti, Generet:2025bqx}, and \textsc{PineAPPL}.
As a first phenomenological application, we apply this framework to the associated production of a $W$ boson and a $D^{(*)}$ meson at the LHC and provide the corresponding public \textsc{PineAPPL} grids.

The $W+D$ process is an ideal benchmark and physics target for several reasons.
First, through the dominant partonic channel $sg \to Wc$, $W+\text{charm}$ production provides a direct handle on the strange-quark PDF~\cite{Baur:1993zd, ATLAS:2014jkm, CMS:2018dxg, CMS:2021oxn, ATLAS:2023ibp, CMS:2023aim}, as well as on the perturbative~\cite{Catani:2004nc} and non-perturbative strange-anti-strange asymmetry of the proton.
Reconstructing an identified $D$ meson rather than a charm-tagged jet avoids the theoretical complications~\cite{Banfi:2006hf} associated with defining jet flavor beyond NLO QCD.
On the theoretical side, $W+\text{charm}$ production has been extensively studied at NLO QCD, including parton-shower matching in major Monte Carlo frameworks~\cite{Alwall:2014hca, Bevilacqua:2021ovq, Sherpa:2024mfk, Bellm:2015jjp}, at fixed-order NLO and NNLO for $W+c$-jet final states~\cite{Stirling:2012vh, Czakon:2020coa, Czakon:2022khx}, and recently at NNLO QCD for $W+D^{(*)}$ production~\cite{Generet:2025bqx}.
Second, current determinations of charm FFs are limited by LEP experimental statistics and tensions between existing datasets.
As demonstrated in Ref.~\cite{Generet:2025bqx}, differential $D$-meson kinematics can be exploited to disentangle the dependence of the cross section on the $D$ ($D^*$) FFs from its dependence on the proton PDFs, making $W+D$ production a prime candidate for a simultaneous PDF and FF fit.

Two theoretical subtleties deserve particular attention in this context.
Experimentally, $W+D$ measurements typically employ an opposite-sign minus same-sign (OS-SS) charge subtraction to suppress charge-symmetric backgrounds such as final-state $g \to c\bar{c}$ splittings.
While this prescription is highly effective for isolating the $sg \to Wc$ channel and sharpening strange-PDF sensitivity, it imposes limitations on the FF side: taking the OS-SS difference cancels charge-symmetric fragmentation contributions (most notably gluon fragmentation $g \to D^\pm$), leaving sensitivity exclusively to the valence-like charge-asymmetric combination\footnote{Note that this issue is avoided within the perturbative fragmentation function formalism \cite{Mele:1990cw}, where all partonic channels are related via perturbative matching coefficients.} and reducing the relative experimental precision.
Consequently, OS-SS observables are best complemented by unsubtracted inclusive measurements when aiming for a full flavor decomposition of charm FFs.
Furthermore, we treat both the charm quark and the $D$-meson as massless in our computation, i.e.~we work in the zero-mass variable-flavor-number scheme (ZM-VFNS).
While this approximation is well justified at transverse momenta well above the charm mass, finite-mass corrections can become relevant at lower $ p_T$, as investigated in the context of meson-mass corrections to NNLO charm FF fits~\cite{Salajegheh:2019nea} and NLO general-mass variable-flavor-number scheme (GM-VFNS) calculations~\cite{Kneesch:2007ey, Alanko:2026ntu}.

The main results of this work can be summarized as follows:
\begin{itemize}
    \item{We have implemented an interface to \textsc{PineAPPL} in \textsc{Stripper}, which is fully general and can be used to produce grids for arbitrary processes through NNLO in QCD, both with and without fragmentation. Such grids can be used to change the PDF set, FF set, $\alpha_s$ value or any of the arbitrary scales used in an NNLO cross section calculation a posteriori without needing to rerun the Monte Carlo integration, enabling simultaneous PDF, FF and $\alpha_s$ fits.}
    \item{We demonstrate this new interface by generating and publishing NNLO grids for the associated production of a $W$-boson and a charm meson.}
    \item{We then use these new grids to do a phenomenological study based on 7 PDF sets, profiling them on an ATLAS dataset to show its impact.}
\end{itemize}
Within the phenomenological study, we find that:
\begin{itemize}
\item{For every PDF set, profiling makes the strange sea harder and reduces its uncertainties by $\mathcal{O}(10\%)$.}
\item{The shape of the lepton's rapidity distribution is almost independent of the FF, while the shape of the charm meson's transverse momentum spectrum is almost independent of the PDFs. The two distributions thus give complementary information.}
\item{Nevertheless, the impact of the profiling on the FF depends strongly on the PDF set used, highlighting the importance of simultaneous fits.}
\end{itemize}

The remainder of this paper is organized as follows. In Section~\ref{sec:comp} we provide the details of our computational framework and the implementation of the \textsc{PineAPPL} interface. In Section \ref{sec:pheno} we apply the implementation to $W+D$ production and discuss PDF, $\alpha_s$ and FF dependence and perform a profiling exercise to demonstrate the potential for global PDF and FF fits. We close in Section~\ref{sec:discussion} with a discussion of the results and an outlook on future applications.

\section{Computational Setup}\label{sec:comp}

\subsection{Interpolation grids with two PDFs and one FF}
\label{sec:pdf_ff_grids}

In collinear factorization, the production of an identified hadron $h$ in proton-proton collisions involves the convolution of the partonic cross section with two initial-state parton distribution functions (PDFs) and one final-state fragmentation function (FF). The PDFs and FF are universal, while the partonic cross section is process-specific. The hadronic cross section can be written as
\begin{align}
\label{eq:factorization}
    \sigma = \sum_{a,b,c} \int_0^1 dx_1\, dx_2\, dz\,
    &f_a(x_1,\mu_F^2)\, f_b(x_2,\mu_F^2)\, D_{c\to h}(z,\mu_{Fr}^2)\nonumber\\
    &\times \hat{\sigma}_{ab\to c}(x_1,x_2,z;\mu_R^2,\mu_F^2,\mu_{Fr}^2),
\end{align}
where $f_a$ and $f_b$ are the proton PDFs for partonic flavors $a$ and $b$, evaluated at momentum fractions $x_1$ and $x_2$, respectively, and $D_{c\to h}$ describes the fragmentation of parton $c$ into the observed hadron $h$ carrying a fraction $z$ of its momentum. The cross section depends on the renormalization scale $\mu_R$, the initial-state factorization scale $\mu_F$, and the final-state fragmentation scale $\mu_{Fr}$.

In a standard Monte Carlo (MC) calculation, the PDFs and FFs are evaluated together with the partonic cross section during phase-space integration. Because NNLO calculations are computationally expensive, it is impractical to repeat the integration every time the PDF or FF set is changed, such as during fits or uncertainty studies. Interpolation grids avoid this by factoring the PDFs, FFs, and strong coupling $\alpha_s$ out of the MC integration. By interpolating the distributions on discrete nodes in $x_1$, $x_2$, $z$, and the central scale $Q^2=\mu_0^2$, the integral in Eq.~\eqref{eq:factorization} for $\mu_R=\mu_F=\mu_{Fr}=\mu_0$ is approximated by
\begin{align}
\label{eq:approximated_formula}
    \sigma \approx \sum_{a,b,c} \sum_{i,j,k,l} \sum_n
    \alpha_s^n(Q_l^2)\, &f_a(x_{1,i},Q_l^2)\, f_b(x_{2,j},Q_l^2)\, D_{c\to h}(z_k,Q_l^2)\,\nonumber\\
    &\times W^{(n)}_{ab\to c}(i,j,k,l),
\end{align}
where $x_{1,i}$, $x_{2,j}$, $z_k$ and $Q_l^2$ are the fixed grid nodes in $x_1$, $x_2$, $z$ and $Q^2$, and $n$ denotes the power of the strong coupling.
The scale choice can depend on the kinematics, so $Q^2$ differs from event to event. During the MC integration, each event weight, prior to being multiplied by the PDFs, FF, and $\alpha_s$, is distributed across the neighboring nodes in $x_1$, $x_2$, $z$, and $\mu_0^2$ using Lagrange polynomials, separately for each partonic channel and perturbative order. The accumulated weights $W^{(n)}_{ab\to c}$ form an interpolation grid that is independent of the input distributions and $\alpha_s$.

Away from the central scale, setting $\mu_t=\xi_t\,\mu_0$ for $t\in \{R,F,Fr\}$, the scale dependence enters through $\alpha_s$, the PDFs and the FF, and through explicit scale logarithms in the partonic cross section. Storing the coefficients of these logarithms separately yields
\begin{align}
\label{eq:approximated_formula_arbitrary_scales}
    \sigma(\xi_R,\xi_F,\xi_{Fr}) \approx
    &\sum_{a,b,c} \sum_{i,j,k,l} \sum_{n,p,q,r}
    \alpha_s^n(\xi_R^2 Q_l^2)\, \ln^p(\xi_R^2)\, \ln^q(\xi_F^2)\, \ln^r(\xi_{Fr}^2)\, \nonumber\\
    &\times f_a(x_{1,i},\xi_F^2 Q_l^2)\, f_b(x_{2,j},\xi_F^2 Q_l^2)\, D_{c\to h}(z_k,\xi_{Fr}^2 Q_l^2)\,\nonumber\\
    &\times W^{(n,p,q,r)}_{ab\to c}(i,j,k,l),
\end{align}
which allows all three scales to be varied independently a posteriori.

To construct the grids, we use \textsc{PineAPPL}~\cite{Carrazza:2020gss,Jezo:2026adf} which is an implementation of the idea outlined above. \textsc{PineAPPL} supports an arbitrary number of PDF and FF convolutions, as well as arbitrary powers of the strong and electroweak coupling. Moreover, the library provides a C API which enables us to interface \textsc{PineAPPL} directly with \textsc{Stripper}.
Interfaces between \textsc{PineAPPL} and other NNLO codes already exist, for example \textsc{Matrix Hawaii}~\cite{Devoto:2025cuf} and the interface to \textsc{NNLOJET}~\cite{Cruz-Martinez:2025ffa}. The interface presented here is the first NNLO implementation of simultaneous PDF and FF interpolation grids for hadron-collider processes.
We use this setup to generate grids for the NNLO calculation of $W^\pm D^{(*)\mp}$ production presented in Ref.~\cite{Generet:2025bqx}.

The grids are filled with the default \textsc{PineAPPL} interpolation settings: cubic Lagrange polynomials with 40 nodes on $[10^2, 10^8]\,\mathrm{GeV}^2$ for $\mu_0^2$ and 50 nodes on $[2\times 10^{-7}, 1]$ for $x_1$, $x_2$, and $z$. Only the finite coefficient of each weight is stored in the grid, decomposed into the coefficients of the scale logarithms. The cancellation of the poles is verified in the direct calculation.

The calculation is split into separate MC runs, one for each contribution and phase-space sector of the subtraction scheme. Each run writes a separate grid with the same kinematic variables and interpolation settings. These grids are then merged with \textsc{PineAPPL}, where the subgrids of the same perturbative order, bin, and partonic channel are summed node by node. Orders and channels that appear in only one of the grids are added to the merged grid. We produce one merged grid per $W$ charge, observable and perturbative order. Each merged grid is then optimized using \textsc{PineAPPL}'s optimization function. The predictions are unchanged up to numerical rounding, while every grid shrinks to about half its original size. Finally, we reduce the total size of the grids further in two ways. First, we remove the orders of scale logarithms that single contributions fill but that cancel in the sum over all contributions. This removes only statistical noise. Second, we interpolate the grids onto fewer nodes, which changes the predictions by much less than their MC uncertainty.

We use MSHT20~\cite{Bailey:2020ooq} as our reference PDF set for the MC calculation as well as for the grid validation and closure tests. Details can be found in Appendix~\ref{sec:validation}. The MC calculation needs a PDF set for the direct histograms and to adapt the sampling. The grids themselves are independent of this choice. 

\subsection{Setup of the calculation}
\label{sec:physics_setup}

We consider the process $pp \to W^\pm(\to \ell^\pm\nu)\,D^{(*)\mp} + X$ at a center-of-mass energy of $\sqrt{s} = 13\,\mathrm{TeV}$, for a single lepton flavor and five massless quark flavors.
We apply Eq.~\eqref{eq:factorization} to $D$-mesons, i.e. $h=D^{(*)}$, by treating the charm quark as massless, as was done in Ref.~\cite{Generet:2025bqx}.
The setup follows the fiducial phase-space definition of the ATLAS $W^\pm D^{(*)\mp}$ measurement~\cite{ATLAS:2023ibp}. Events are required to contain
\begin{itemize}
    \item at least one charged lepton with $p_T(\ell) > 30\,\mathrm{GeV}$ and $|\eta(\ell)| < 2.5$, and
    \item at least one $D$-meson with $p_T(D) > 8\,\mathrm{GeV}$ and $|\eta(D)| < 2.2$.
\end{itemize}
All cross sections are defined as the difference between two charge combinations of the $W$-boson and the $D$-meson, namely opposite-sign (OS) minus same-sign (SS):
\begin{align}
  \sigma^{\mathrm{OS-SS}}(pp \to W^+ D) &= \sigma(pp \to W^+ D^-) - \sigma(pp \to W^+ D^+) \,, \label{eq:osss_wplus} \\
  \sigma^{\mathrm{OS-SS}}(pp \to W^- D) &= \sigma(pp \to W^- D^+) - \sigma(pp \to W^- D^-) \,, \label{eq:osss_wminus}
\end{align}
and similarly for the $D^{*\pm}$ cross sections. This difference suppresses contributions from final-state $g \to c\bar{c}$ splittings. In the MC calculation that filled the grids, it is taken directly at the level of the FF, i.e., the FF is composed of the difference
\begin{equation}
\label{eq:ff_charge_difference}
    D_{i\to (D^+-D^-)}(z,\mu_{Fr}^2) = D_{i\to D^+}(z,\mu_{Fr}^2)-D_{i\to D^-}(z,\mu_{Fr}^2)
\end{equation}
for each partonic flavor $i$. By charge conjugation, the gluon FF satisfies $D_{g\to D^+}=D_{g\to D^-}$ and therefore vanishes in this combination. Consequently, contributions from the gluon FF dropped out of the MC calculation and are therefore not accounted for in the grids. Since the gluon FF cancels in the OS$-$SS difference for any FF set, the grids are valid for any OS$-$SS observable. In particular, they are valid for the ATLAS data of Ref.~\cite{ATLAS:2023ibp}. The grids are publicly available on Zenodo~\cite{zenodo}.

We produce grids for two observables: the differential cross sections in the lepton pseudo-rapidity $|\eta(\ell)|$ and in the $D$-meson transverse momentum $p_T(D)$. Both are binned as in the ATLAS measurement, with five bins each. The bin edges are $0$, $0.5$, $1$, $1.5$, $2$ and $2.5$ for $|\eta(\ell)|$, and $8$, $12$, $20$, $40$ and $80\,\mathrm{GeV}$ for $p_T(D)$, where the last bin contains all events with $p_T(D) > 80\,\mathrm{GeV}$. The LO contribution and the NLO and NNLO corrections are stored in separate grids. That means with one grid per $W$ charge, observable and perturbative order there are twelve grids. The same grids are used for both $D^\pm$ and $D^{*\pm}$, since the meson species enters only through the FF.

Electroweak parameters are fixed in the $G_\mu$ scheme using the Fermi constant $G_\mu = 1.1663787\times 10^{-5}\,\mathrm{GeV^{-2}}$ and the gauge-boson masses and widths
\begin{align}
    m_W &= 80.379\,\mathrm{GeV}\,, & \Gamma_W &= 2.085\,\mathrm{GeV}\,, \nonumber\\
     m_Z &= 91.1876\,\mathrm{GeV}\,, & \Gamma_Z &= 2.4952\,\mathrm{GeV}\,.
\end{align}
For the CKM matrix, we use values based on the PDG averages~\cite{ParticleDataGroup:2020ssz}:
\begin{equation}
\label{eq:ckm}
    V =
    \begin{pmatrix}
        0.97401 & 0.22636 & 0. \\
        0.22650 & 0.9732  & 0. \\
        0.00361 & 0.0405  & 1.
    \end{pmatrix}
\end{equation}
The central renormalization, factorization, and fragmentation scales are set to
\begin{equation}
    \mu_0 = \sqrt{m_W^2+p_T(W)^2}\,.
\end{equation}
Our computation employs tree-level matrix elements from the \textsc{Avh} library~\cite{Bury:2015dla}, one-loop matrix elements from \textsc{OpenLoops}~\cite{Cascioli:2011va, Buccioni:2017yxi, Buccioni:2019sur}, and an implementation of the two-loop matrix elements for the $0 \to q\bar{q} W(\to \ell\nu)g$ processes~\cite{Gehrmann:2011ab} using \textsc{GiNaC}~\cite{Bauer:2000cp, Vollinga:2004sn} to evaluate the appearing generalized polylogarithms.

\section{Phenomenology}\label{sec:pheno}
\subsection{PDFs, FFs and uncertainties}
\label{sec:pdf_ff_unc}

Everything in Section~\ref{sec:physics_setup} is fixed in the grids. The PDFs, the FFs, $\alpha_s$ and the scale factors $\xi_R$, $\xi_F$ and $\xi_{Fr}$ are chosen when the grids are convolved. This section lists the choices we make in this work. For the scale uncertainty, we use a 15-point variation around $\mu_0$, where each of the three scales is varied independently up and down by a factor of two, and combinations in which two scales differ by a factor of four are omitted. The scale uncertainty is the envelope of those 15 predictions.

All PDF sets are NNLO sets taken from \textsc{LHAPDF}~\cite{Buckley:2014ana}. To compare predictions across different PDF sets, we consider the reference set MSHT20 as well as ATLASpdf21~\cite{ATLAS:2021vod}, NNPDF3.1~\cite{NNPDF:2017mvq}, NNPDF4.0~\cite{NNPDF:2021njg}, CT18A~\cite{Hou:2019efy}, CT25~\cite{Ablat:2025gdb} and ABMP16~\cite{Alekhin:2017kpj}.\footnote{\raggedright The corresponding \textsc{LHAPDF} sets are \texttt{MSHT20nnlo\_as118}, \texttt{ATLASpdf21\_T1}, \texttt{NNPDF31\_nnlo\_as\_0118}, \texttt{NNPDF40\_nnlo\_as\_01180}, \texttt{CT18ANNLO}, \texttt{CT25NNLO} and \texttt{ABMP16als118\_5\_nnlo}.}

The PDF uncertainty of an observable $X$ is computed from the values of $X$ obtained with the error members of the PDF set. For Hessian sets with two members per eigenvector, such as MSHT20, ATLASpdf21, CT18A and CT25, we use the symmetric prescription
\begin{equation}
\label{eq:pdf_unc_pairs}
    \Delta X_{\mathrm{PDF}} = \frac{1}{2}\sqrt{\sum_k \left(X_k^+ - X_k^-\right)^2}\,,
\end{equation}
where $X_k^+$ and $X_k^-$ are the values of $X$ obtained with the two members of eigenvector $k$. ABMP16 is a Hessian set with one member per eigenvector. In this case, the uncertainty is
\begin{equation}
\label{eq:pdf_unc_single}
    \Delta X_{\mathrm{PDF}} = \sqrt{\sum_k\left(X^{(k)}-X^{(0)}\right)^2}\,,
\end{equation}
where $X^{(k)}$ is the value of $X$ obtained with the member of eigenvector $k$ and $X^{(0)}$ the value obtained with the central member. NNPDF3.1 and NNPDF4.0 are sets of MC replicas. For these sets, the central value is the mean over the replicas and the uncertainty is their standard deviation,
\begin{equation}
\label{eq:pdf_unc_replicas}
    \langle X\rangle = \frac{1}{N}\sum_{r=1}^{N} X^{(r)}\,,
    \qquad
    \Delta X_{\mathrm{PDF}}
    = \sqrt{\frac{1}{N-1}\sum_{r=1}^{N}\left(X^{(r)}-\langle X\rangle\right)^2}\,,
\end{equation}
where $X^{(r)}$ is the value of $X$ obtained with replica $r$. All PDF uncertainties are given at the 68\% confidence level (CL). The members of CT18A correspond to the 90\% CL, so for this set the result of Eq.~\eqref{eq:pdf_unc_pairs} is divided by $1.645$. The error set of ATLASpdf21 contains, in addition to its 21 eigenvector pairs, 10 members that represent model and parametrization variations. For this set, Eq.~\eqref{eq:pdf_unc_pairs} gives the contribution of the eigenvectors, and the shifts of $X$ under the variations are added to it in quadrature, separately for upward and downward shifts. Its PDF uncertainties are therefore asymmetric.

For the FF sets, we follow Ref.~\cite{Generet:2025bqx} and use the NNLO fits \textsc{SMSKA19}~\cite{Salajegheh:2019nea} for $D^\pm$ and \textsc{SKM18}~\cite{Soleymaninia:2017xhc} for $D^{*\pm}$. The OS$-$SS FFs of Eq.~\eqref{eq:ff_charge_difference} are built from these sets and DGLAP evolved \cite{Gribov:1972ri, Altarelli:1977zs, Dokshitzer:1977sg} at NNLL with \textsc{APFEL}~\cite{Bertone:2013vaa}.

\subsection{PDF dependence}
\label{sec:pdfs}
At LO, the channels $sg \to W^-c$ and $\bar{s}g \to W^+\bar{c}$ give 90\% and 93\% of the fiducial $W^-D^{*+}$ and $W^+D^{*-}$ cross sections, respectively, for every PDF set considered here. The rest comes from the Cabibbo-suppressed channels. The production of $W^\pm D^{(*)\mp}$ therefore tests the strange-quark PDFs, for which the PDF groups use different data and make different assumptions. With the grids, it is cheap to compare current PDF sets and to see how much they differ in the observables measured by ATLAS.

We compare the seven NNLO sets of Section~\ref{sec:pdf_ff_unc}, which fall into two groups according to how they treat the strange asymmetry $s-\bar{s}$. The sets MSHT20, NNPDF3.1 and NNPDF4.0 fit it~\cite{Bailey:2020ooq,NNPDF:2017mvq,NNPDF:2021njg}, while ATLASpdf21, ABMP16, CT18A and CT25 have $s=\bar{s}$ at their input scale~\cite{ATLAS:2021vod,Alekhin:2017kpj,Hou:2019efy}.\footnote{The parametrization of the strange-quark PDF of CT25 is not described in Ref.~\cite{Ablat:2025gdb}. We have checked that $s=\bar{s}$ holds in the \texttt{CT25NNLO} set at its input scale.} In these four sets, a strange asymmetry can only arise through the perturbative evolution~\cite{Catani:2004nc}, except for CT18A, which enforces $s=\bar{s}$ at all scales. None of the sets includes the ATLAS $W^\pm D^{(*)\mp}$ data~\cite{ATLAS:2023ibp}.

\begin{figure}[tbp]
    \centering
    \includegraphics[width=1.\textwidth]{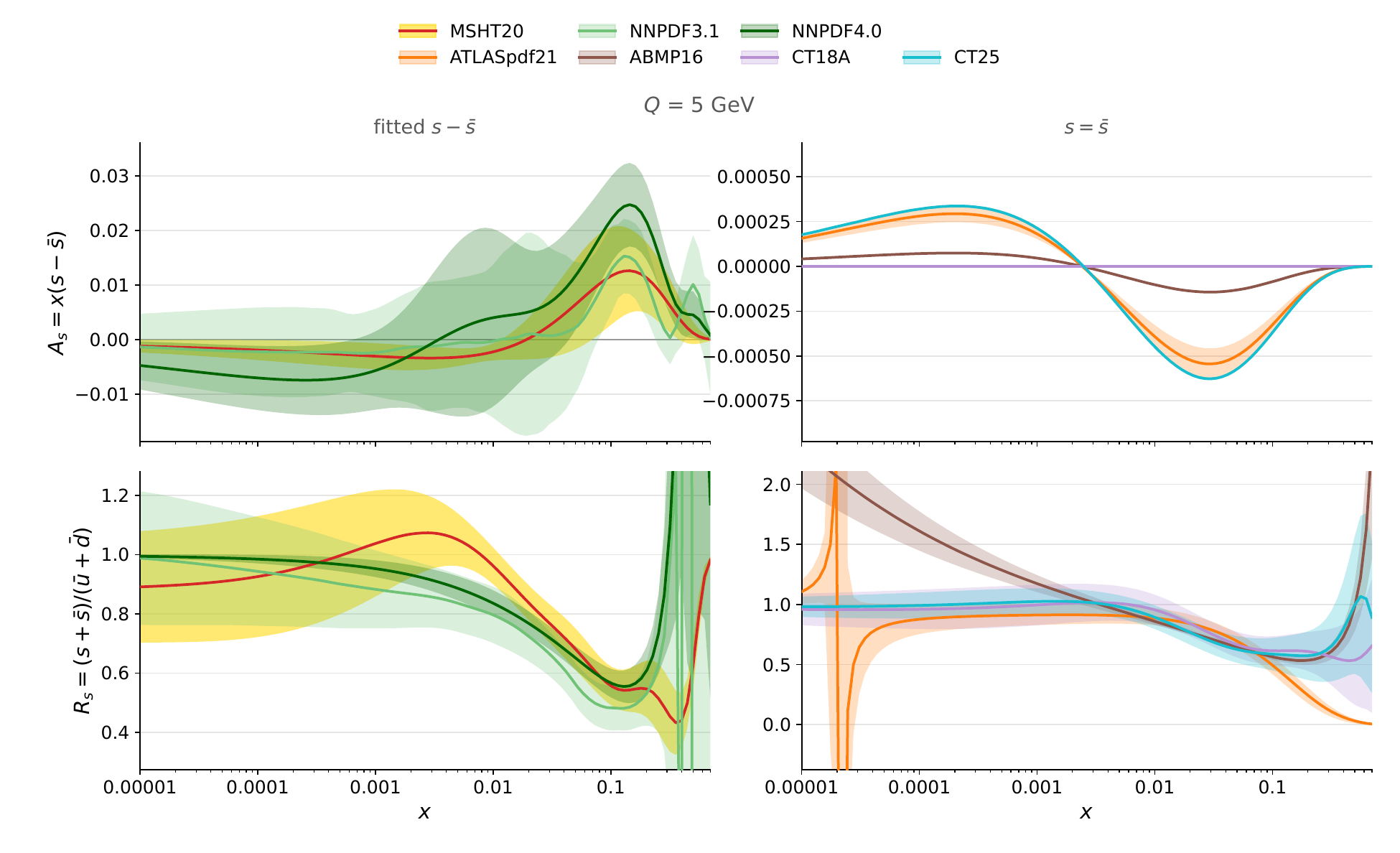}%
    \caption{At scale $Q = 5$~GeV: Strange-quark asymmetry $A_s = x(s - \bar{s})$, and the ratio $R_s = (s + \bar{s})/(\bar{u} + \bar{d})$, with their PDF uncertainties. Left: the sets that fit $s - \bar{s}$. Right: the sets with $s = \bar{s}$ at their input scale (ATLASpdf21, ABMP16, CT25), in which an asymmetry can only arise through the evolution. In the case of CT18A $s = \bar{s}$ is enforced at every scale.}
    \label{fig:strange_Q5GeV_no_xs}
\end{figure}

Fig.~\ref{fig:strange_Q5GeV_no_xs} compares the strange-quark PDFs of the seven sets at $Q=5$~GeV. They differ in the asymmetry of the strange sea, in its size and in its $x$ dependence. The lower panels show the size of the strange sea relative to the light-quark sea, $R_s = (s+\bar{s})/(\bar{u}+\bar{d})$, and the upper panels show the asymmetry $A_s = x(s-\bar{s})$. The asymmetry is significant only in the sets that fit it, and more than an order of magnitude smaller in the others, where it can only come from the evolution.

To see how these differences show up in the cross sections, we compute the observables measured by ATLAS with each set. These are the distributions in $|\eta(\ell)|$ and $p_T(D)$ in five bins each, the fiducial cross sections $\sigma_{\mathrm{fid}}$ and the charge ratios
\begin{equation}
\label{eq:charge_ratio}
    R_c(D^{(*)\pm}) = \frac{\sigma_{\rm fid}(W^+D^{(*)-})}{\sigma_{\rm fid}(W^-D^{(*)+})}\,.
\end{equation}
The distributions are considered both in absolute form and normalized to the fiducial cross section of the same channel. All predictions are obtained from the grids at the central scale $\mu_0$, with the FFs of Section~\ref{sec:pdf_ff_unc}, and their PDF uncertainties are computed as described there.

The distributions are shown as ratios to the MSHT20 prediction, together with their PDF uncertainties. ATLAS measured the $D^\pm$ and $D^{*\pm}$ channels separately. We show only the $D^{*\pm}$ channels here, since the two meson species differ only in the FF, which largely cancels in these ratios. The corresponding figures for $D^\pm$ are provided as ancillary files.

\begin{figure}[tbp]
    \centering
    \includegraphics[width=1.\textwidth]{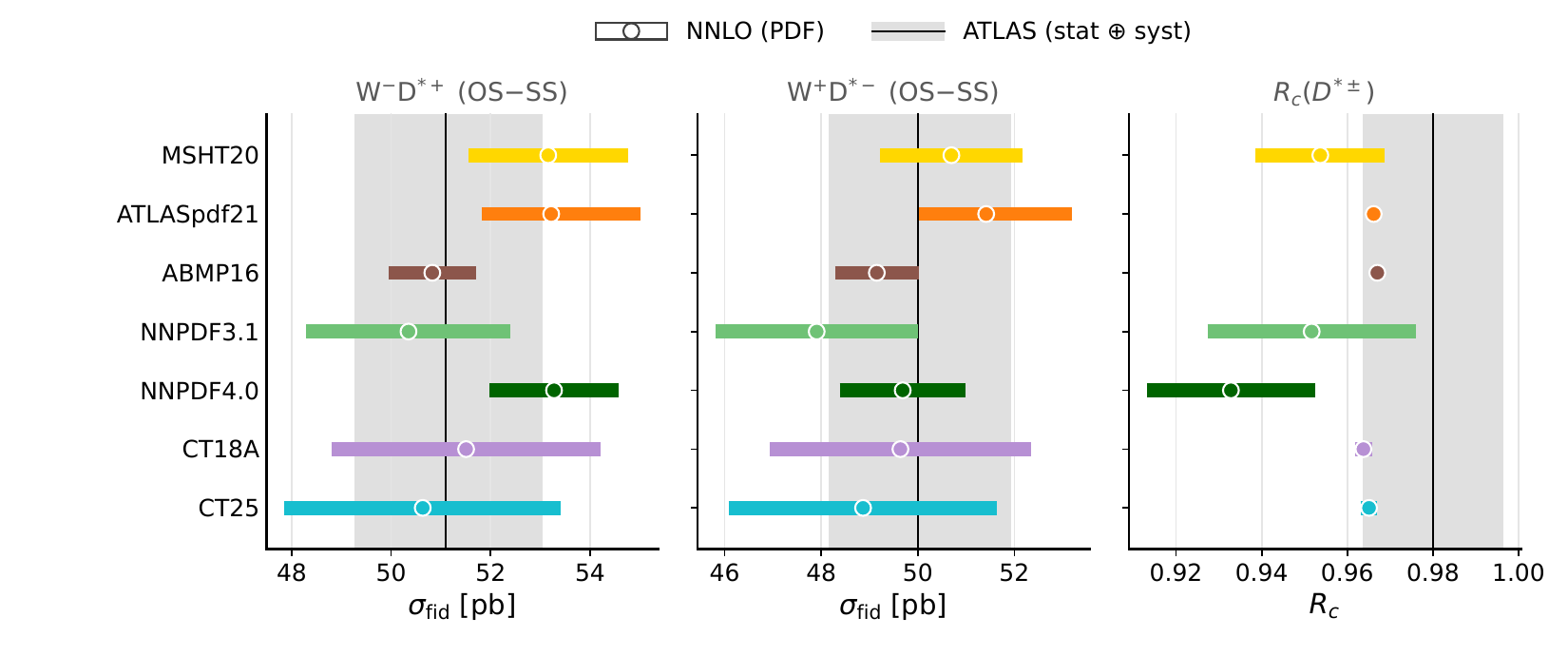}%
    \caption{Fiducial cross sections $\sigma_{\rm fid}$ of the two $D^{*\pm}$ channels (left, center) and the charge ratio $R_c(D^{*\pm})$ (right) at NNLO for seven PDF sets. The dots are the central predictions and the bars are their PDF uncertainties. The vertical line is the central value of the ATLAS measurement with its total uncertainty given by the gray band.}
    \label{fig:sets_fiducial}
    \label{fig:sets_rc}
\end{figure}

\begin{figure}[tbp]
    \centering
    \includegraphics[width=1.\textwidth]{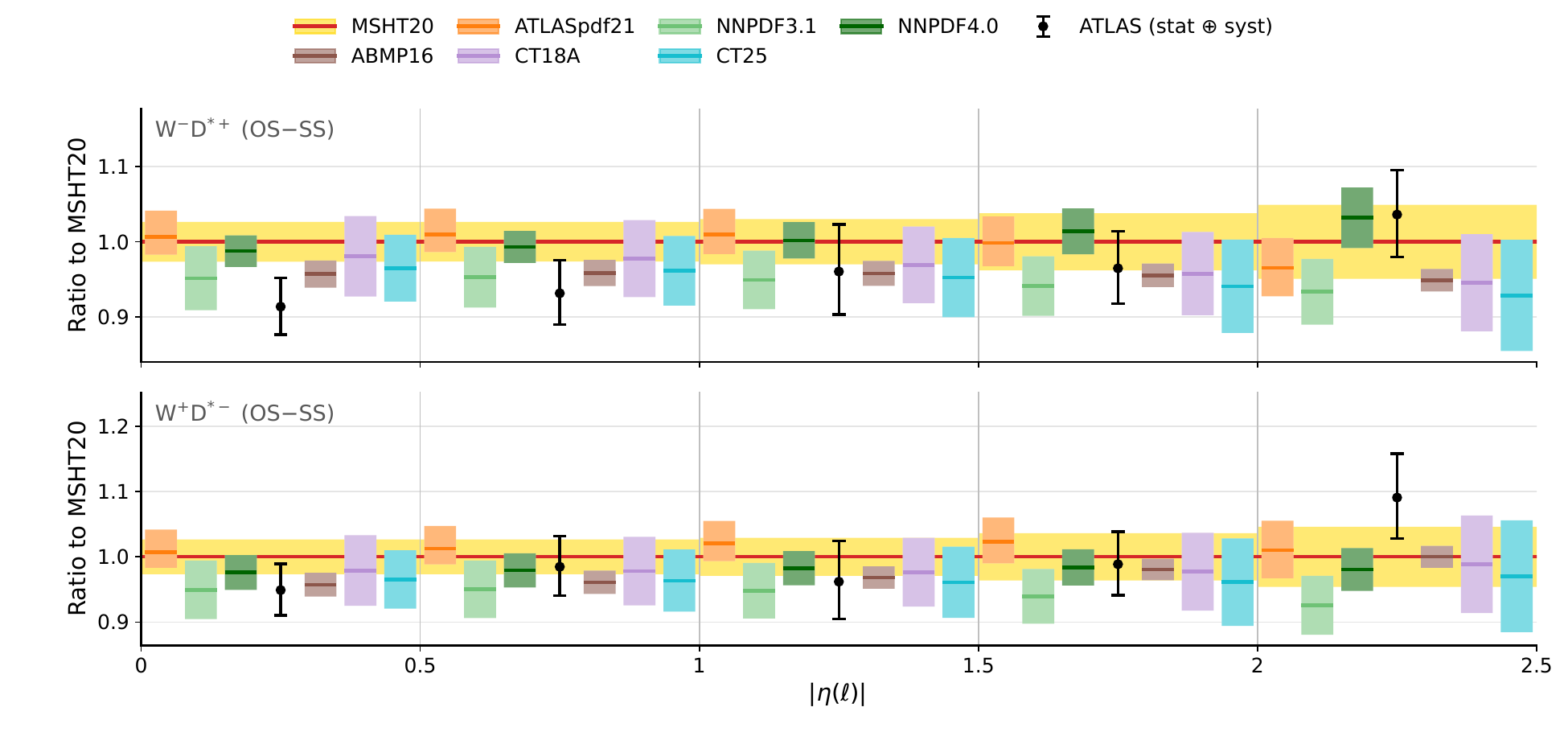}%
    \caption{Differential cross sections in the lepton pseudo-rapidity $|\eta(\ell)|$ of the two $D^{*\pm}$ channels at NNLO with seven PDF sets, divided by the MSHT20 prediction. Lines are the central prediction and the boxes are their corresponding PDF uncertainty. The ATLAS data are shown with their total uncertainties.}
    \label{fig:sets_eta}
\end{figure}

\begin{figure}[tbp]
    \centering
    \includegraphics[width=1.\textwidth]{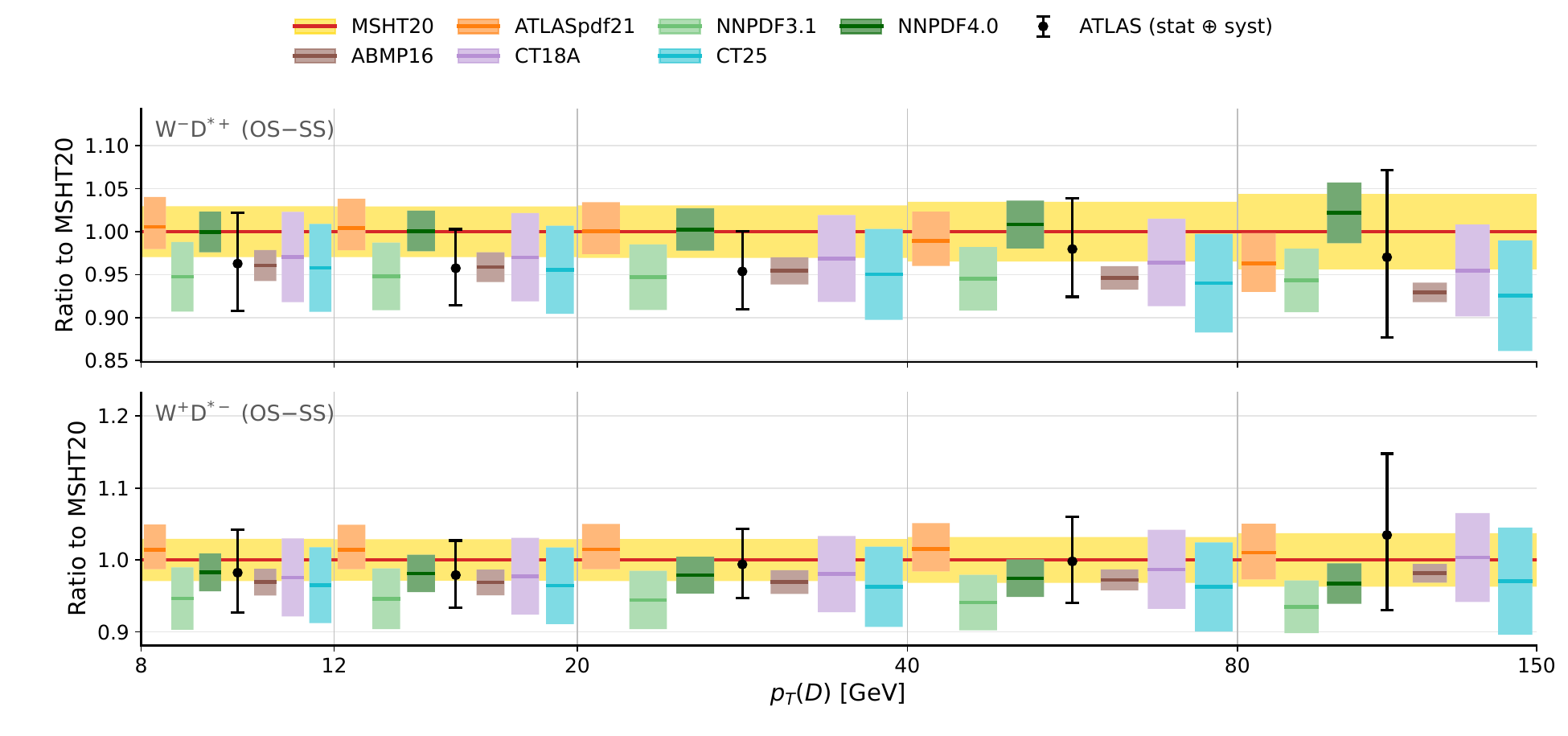}%
    \caption{As Fig.~\ref{fig:sets_eta}, for the differential cross sections in the $D$-meson transverse momentum $p_T(D)$. The last bin contains all events with $p_T(D) > 80$~GeV.}
    \label{fig:sets_pt}
\end{figure}

The fiducial cross sections of the seven sets are shown in the left and center panels of Fig.~\ref{fig:sets_fiducial} and lie within 7\% of each other. The absolute distributions are shown in Figs.~\ref{fig:sets_eta} and~\ref{fig:sets_pt}. If a set differed from MSHT20 only in normalization, its ratio would be the same in every bin and equal to the ratio of the two fiducial cross sections. This is nearly the case, since the ratio stays within about 1.5\% of this value in all but the last bin of each distribution. Only in the last bin does it deviate by up to 4\%, a difference in shape that we discuss below for the normalized distributions. The sets thus differ mostly in normalization.


However, the data cannot resolve these differences in normalization for two reasons. First, the measured fiducial cross sections have an uncertainty of about 4\%, and all seven predictions agree with them within about one standard deviation. Second, the normalization of the predictions is itself uncertain. The scale uncertainty is about 5\%, and the uncertainty of the FF, which mainly affects the normalization, is only slightly smaller~\cite{Generet:2025bqx}. The uncertainties of the data and of the predictions are comparable to the differences between the sets, which means the absolute cross sections cannot distinguish between them.

The charge ratio $R_c$ is shown in the right panel of Fig.~\ref{fig:sets_rc}. In this ratio, the dependence on the FF, the scales and $\alpha_s$ largely cancels, which makes it a clean probe of the PDFs. More specifically, it probes the difference between quarks and antiquarks. At LO, $W^-D^{(*)+}$ is produced from $s$ and $d$ quarks and $W^+D^{(*)-}$ from $\bar{s}$ and $\bar{d}$ antiquarks, so $R_c$ differs from one only through the differences $s-\bar{s}$ and $d-\bar{d}$. With $s=\bar{s}$, only the second one remains, which is well constrained and enters only through the Cabibbo-suppressed channels. The sets with $s=\bar{s}$ therefore agree well with each other and have PDF uncertainties at the per-mille level.

In the sets that fit $s-\bar{s}$, the strange asymmetry contributes as well. It is positive at $x\gtrsim 0.02$ (Fig.~\ref{fig:strange_Q5GeV_no_xs}), which favors the $W^-$ channel, so these sets predict lower values. Their uncertainties are also about ten times larger, since the asymmetry is not well constrained. The value measured by ATLAS for $D^{*\pm}$ lies above all predictions, which implies it favors a lower strange asymmetry.

\begin{figure}[tbp]
    \centering
    \includegraphics[width=1.\textwidth]{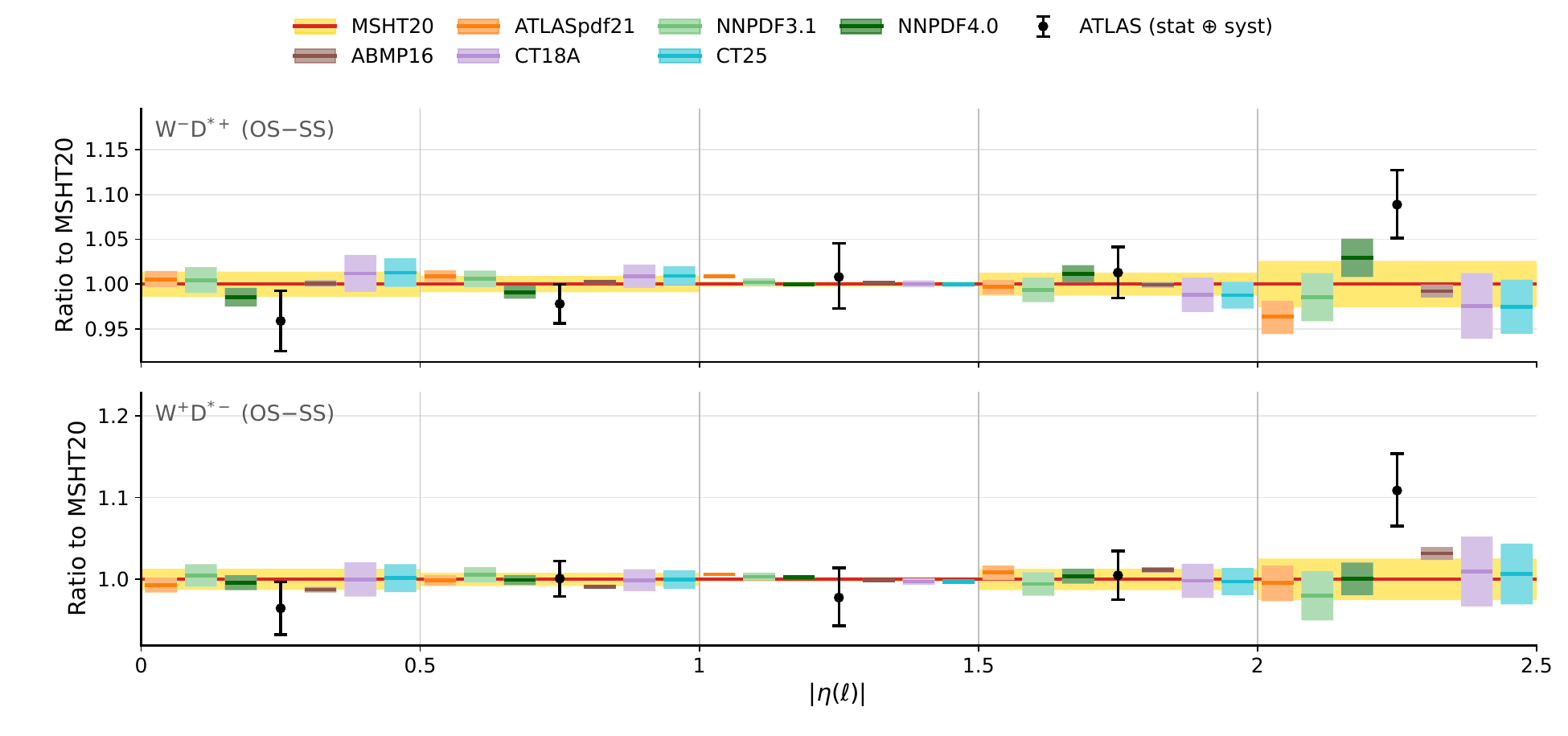}%
    \caption{As Fig.~\ref{fig:sets_eta}, for the normalized distributions $(1/\sigma)\,{\rm d}\sigma/{\rm d}|\eta(\ell)|$.}
    \label{fig:sets_eta_norm}
\end{figure}

The normalized $|\eta(\ell)|$ distributions are shown in Fig.~\ref{fig:sets_eta_norm}. The dependence on the scales, the FF and $\alpha_s$ largely cancels here as well, and the uncertainties that remain are below one percent. A more forward lepton corresponds on average to a larger $x$ of the strange quark, so the shape of the $|\eta(\ell)|$ distribution probes the $x$ dependence of the strange sea. It is thus complementary to $R_c$, which probes the asymmetry. In all channels, the data lie below all predictions in the lowest $|\eta(\ell)|$ bin and above them in the highest one. A strange sea that falls off less steeply with $x$ could account for this trend, which we test with the profiling in Section~\ref{sec:profiling}.

\begin{figure}[tbp]
    \centering
    \includegraphics[width=1.\textwidth]{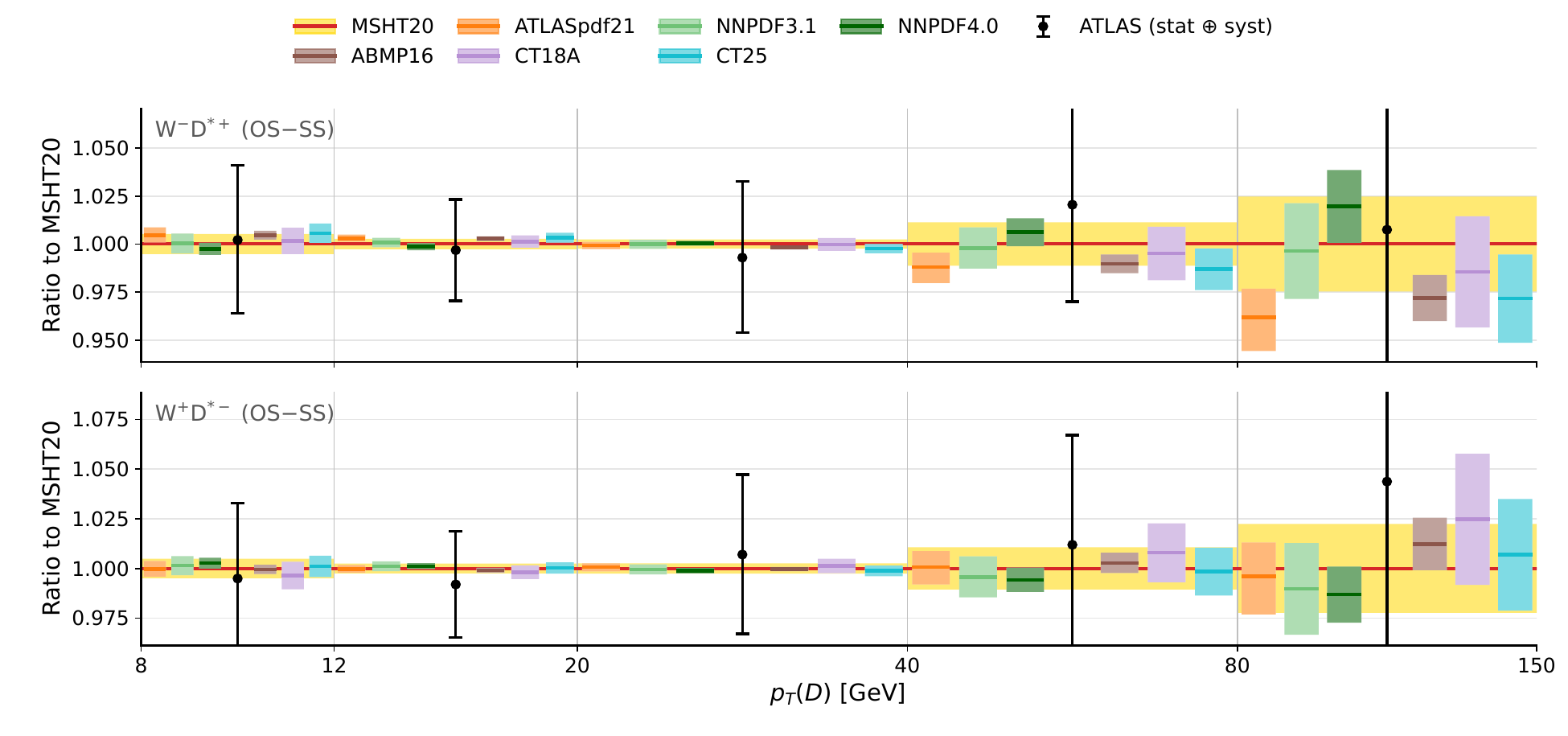}%
    \caption{As Fig.~\ref{fig:sets_pt}, for the normalized distributions $(1/\sigma)\,{\rm d}\sigma/{\rm d}p_T(D)$.}
    \label{fig:sets_pt_norm}
\end{figure}

In the normalized $p_T(D)$ distributions of Fig.~\ref{fig:sets_pt_norm}, the differences between the sets are far smaller than the uncertainties of the data. These distributions therefore cannot distinguish between the PDF sets. They are instead a handle on the FF, since their shape depends strongly on the transverse-momentum spectrum of the charm quark in the hard scattering and on the shape of the FF, but only weakly on the PDFs. We therefore add them to the profiling in Section~\ref{sec:profiling}, where the FF is fitted together with the PDFs.

\subsection{\texorpdfstring{$\alpha_s$}{alpha s} dependence}
\label{sec:alphas}
The predictions depend on $\alpha_s$ in two ways: explicitly through the partonic cross section and implicitly through the PDFs, which are fitted at a fixed value of $\alpha_s(m_Z)$. The PDF4LHC recommendation for LHC predictions is $\alpha_s(m_Z)=0.1180\pm0.0010$~\cite{PDF4LHCWorkingGroup:2022cjn}, which is consistent with the PDG average $\alpha_s(m_Z) = 0.1180 \pm 0.0009$~\cite{ParticleDataGroup:2026mpi}. In this section, we estimate the uncertainty of our predictions that corresponds to $\delta\alpha_s = 0.001$.

To this end, we use variants of the PDF sets  that the PDF groups provide at $\alpha_s(m_Z) = 0.116$, $0.117$, $0.119$ and $0.120$ in addition to the sets at $0.118$ used so far. Such variants exist for all of the sets considered, except for ATLASpdf21. For each of the other six sets, we compute NNLO predictions from the grids with the central member at each of the five values of $\alpha_s(m_Z)$. The same value of $\alpha_s$ is used in the PDFs and in the partonic cross section. The FFs are kept fixed at $\alpha_s(m_Z)=0.118$, since no FF sets at other values are available. The estimated $\alpha_s$ dependence therefore includes the effects of the PDFs and of the partonic cross section, but not of changes in the evolution of the FFs.

The $\alpha_s$ uncertainty of a prediction $X$ follows from a linear fit through its values at the five values of $\alpha_s(m_Z)$,
\begin{equation}
    X(\alpha_s) \approx X(0.118) + b_X\,(\alpha_s-0.118),
\end{equation}
where $b_X$ is the fitted slope. The uncertainty is then obtained by propagating $\delta\alpha_s=0.001$:
\begin{equation}
\label{eq:alphas_uncertainty}
    \delta_{\alpha_s}X = \left|\frac{dX}{d\alpha_s}\right|\delta\alpha_s = |b_X|\times 0.001.
\end{equation}

\begin{figure}[tbp]
    \centering
    \includegraphics[width=1.\textwidth]{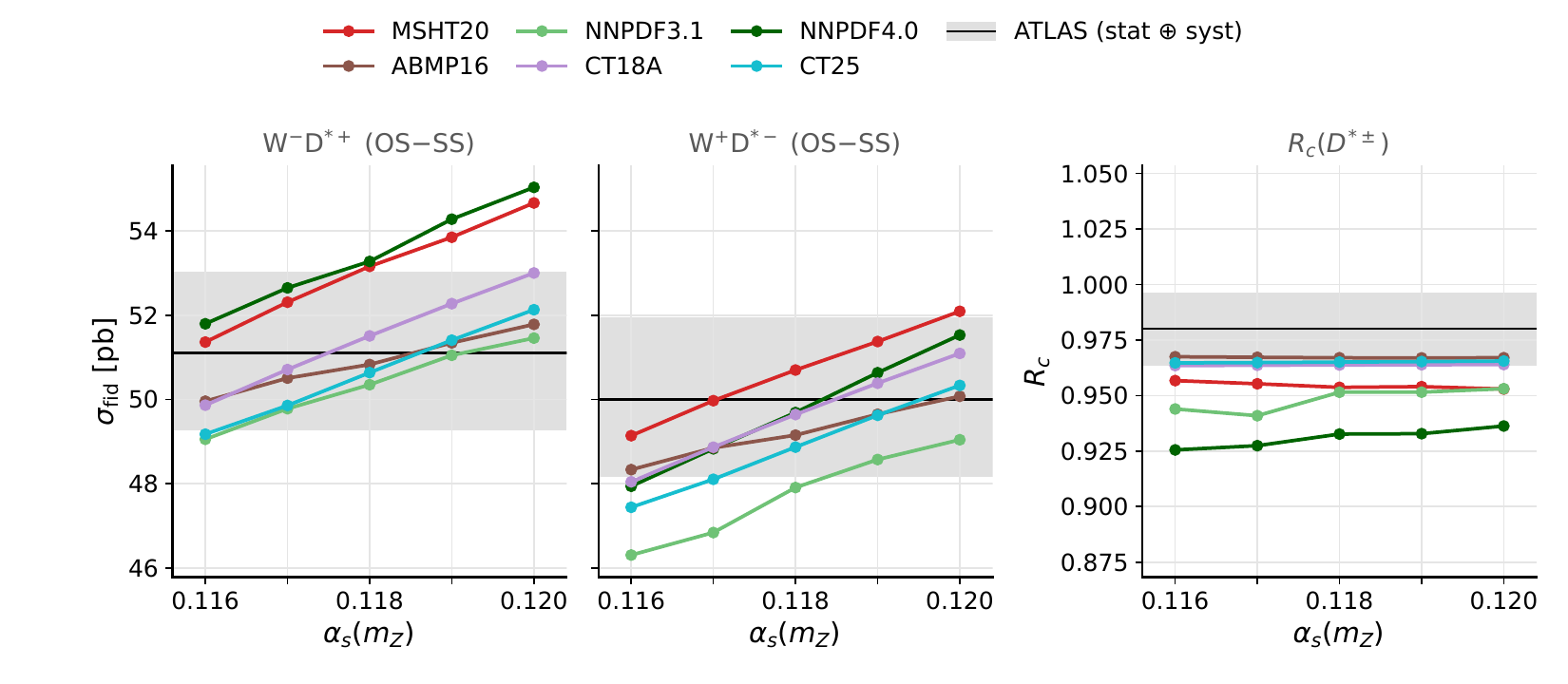}%
        \caption{Fiducial cross sections of the two $D^{*\pm}$ channels (left, center) and the charge ratio $R_c(D^{*\pm})$ (right) at NNLO as a function of $\alpha_s(m_Z)$, from each PDF group's fits at $\alpha_s(m_Z) = 0.116$--$0.120$. The gray band shows the ATLAS measurement with its total uncertainty.}
    \label{fig:alphas_fiducial}
    \label{fig:alphas_rc}
\end{figure}

\begin{figure}[tbp]
    \centering
    \includegraphics[width=1.\textwidth]{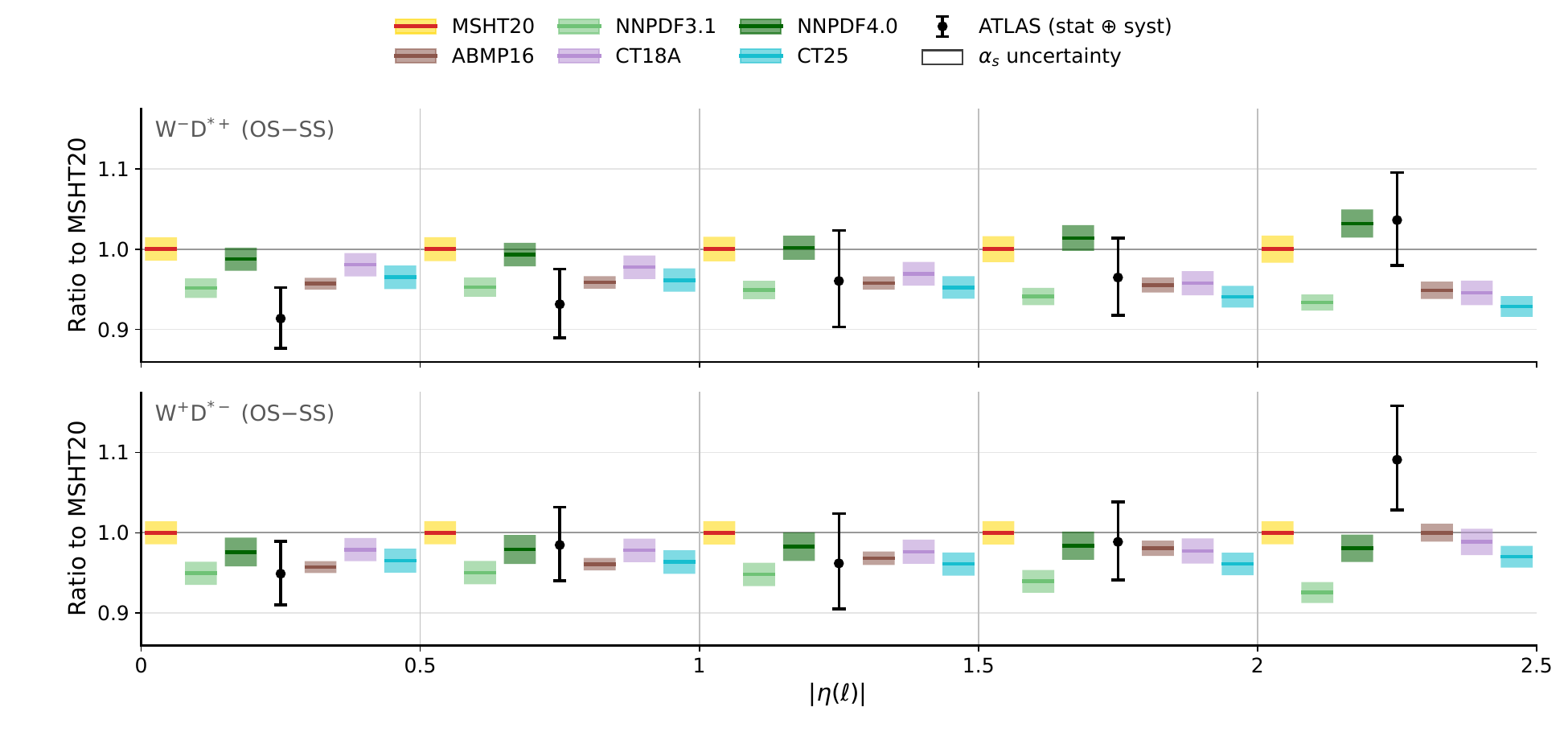}%
    \caption{Distributions in the lepton pseudo-rapidity $|\eta(\ell)|$ of the two $D^{*\pm}$ channels at NNLO for six PDF families, divided by the MSHT20 prediction at $\alpha_s(m_Z)=0.118$. Lines: predictions at $\alpha_s(m_Z)=0.118$. Boxes: $\alpha_s$ uncertainty. Points: ATLAS data with their total uncertainties.}
    \label{fig:alphas_eta}
\end{figure}

\begin{figure}[tbp]
    \centering
    \includegraphics[width=1.\textwidth]{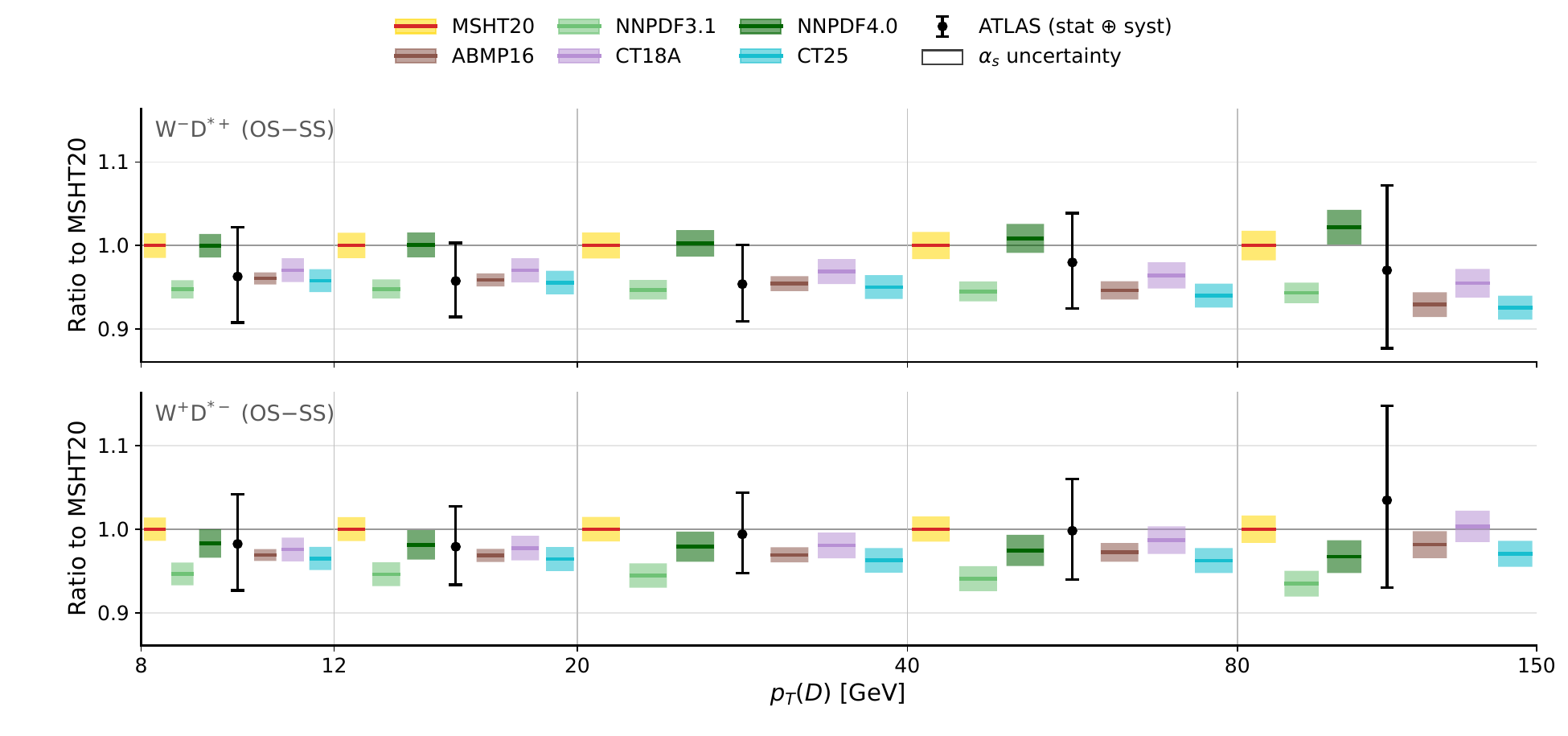}%
    \caption{As Fig.~\ref{fig:alphas_eta}, for the distributions in the $D$-meson transverse momentum $p_T(D)$.}
    \label{fig:alphas_pt}
\end{figure}

\begin{figure}[tbp]
    \centering
    \includegraphics[width=1.\textwidth]{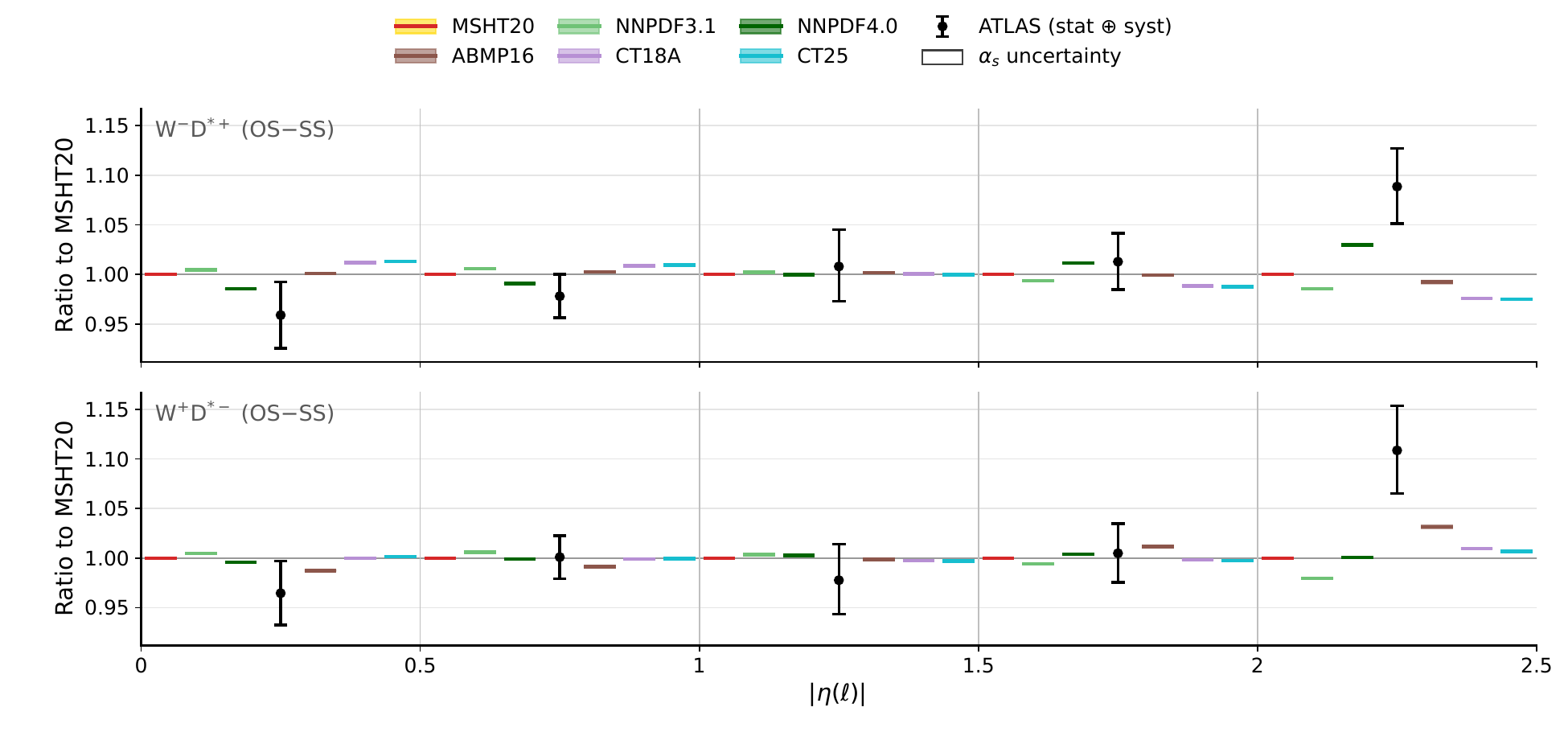}%
    \caption{As Fig.~\ref{fig:alphas_eta}, for the normalized distributions.}
    \label{fig:alphas_eta_norm}
\end{figure}

\begin{figure}[tbp]
    \centering
    \includegraphics[width=1.\textwidth]{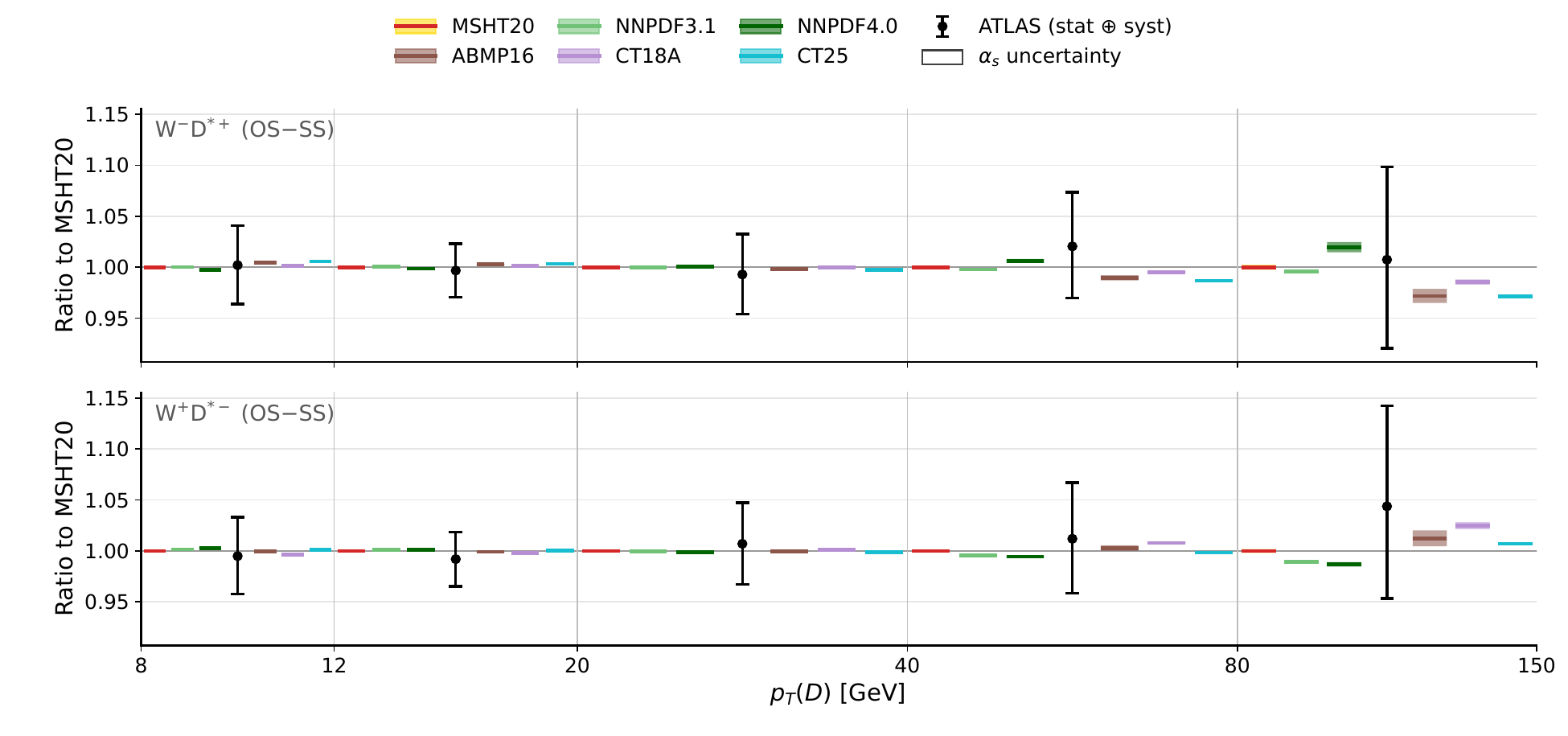}%
    \caption{As Fig.~\ref{fig:alphas_pt}, for the normalized distributions.}
    \label{fig:alphas_pt_norm}
\end{figure}

The fiducial cross sections are shown as a function of $\alpha_s(m_Z)$ in the left and center panels of Fig.~\ref{fig:alphas_fiducial}. Their dependence on $\alpha_s(m_Z)$ is roughly linear over the whole range, so a linear fit is adequate. In the charge ratio $R_c$, the dependence largely cancels, as shown in the right panel of Fig.~\ref{fig:alphas_rc}. The absolute distributions are shown with their $\alpha_s$ uncertainties in Figs.~\ref{fig:alphas_eta} and~\ref{fig:alphas_pt}. The $\alpha_s$ uncertainty is of similar size in every bin, so most of it drops out of the normalized distributions in Figs.~\ref{fig:alphas_eta_norm} and~\ref{fig:alphas_pt_norm}. There, it is only a few per mille, which is well below the uncertainties of the ATLAS data for all six sets.

The main fits of the profiling in Section~\ref{sec:profiling} use only normalized distributions and charge ratios. For these, the $\alpha_s$ dependence is small compared with both the experimental and the PDF uncertainties. We therefore keep $\alpha_s(m_Z)=0.118$ fixed in the profiling.

\subsection{Simultaneous PDF and FF profiling}
\label{sec:profiling}
We estimate the impact of the ATLAS $W^\pm D^{(*)\mp}$ data~\cite{ATLAS:2023ibp} on the PDFs and on the FF by Hessian profiling~\cite{Paukkunen:2014zia,Camarda:2015zba}. This extends the study of Ref.~\cite{Generet:2025bqx}, in which two PDF sets were profiled with the normalized $|\eta(\ell)|$ distributions and the charge ratios, while the FF was kept fixed. With the grids, it is cheap to go further in three ways: the FF is profiled together with the PDFs, the normalized $p_T(D)$ distributions are added to the data, and all seven PDF sets of Section~\ref{sec:pdf_ff_unc} are profiled.

To see what each distribution constrains, we fit the normalized $|\eta(\ell)|$ and $p_T(D)$ distributions separately and together. Each of the three fits includes the four channels $W^\pm D^\mp$ and $W^\pm D^{*\mp}$ and the two charge ratios $R_c(D^\pm)$ and $R_c(D^{*\pm})$. Since the normalized bins of a channel add up to one, the last bin of each channel is left out. The covariance matrix $C$ of the data is built separately for the two distributions. For the $|\eta(\ell)|$ distributions, the measurement provides the shift of each bin under each source of systematic uncertainty. We take each source as fully correlated between all bins and channels, symmetrize its upward and downward shifts, and add the published statistical covariance matrix. The shifts are used as published and are not rescaled to the predictions. For the $p_T(D)$ distributions, only the total covariance matrix of each meson species is published, so $D^\pm$ and $D^{*\pm}$ are uncorrelated there. Correlations between the $|\eta(\ell)|$ and $p_T(D)$ distributions are not available and are set to zero in the combined fit. The two distributions are measured from the same events, so they share the uncertainty of the overall normalization, but this largely cancels in the normalized distributions. We assume that the remaining correlations between the two shapes are small.

In the fits, the PDFs and the FF can only move along a fixed set of directions. For the PDFs, these are the eigenvectors of the set, each with a nuisance parameter $\theta_k$. The predictions depend on these parameters in a piecewise-linear way,
\begin{equation}
    T(\vec{\theta}) = T^{(0)} + \sum_k |\theta_k|\,\big(T^{(m_k)}-T^{(0)}\big)\,,
\end{equation}
where $T^{(m)}$ is the NNLO prediction obtained from the grids with member $m$ of the PDF set and the FFs of Section~\ref{sec:pdf_ff_unc}. Here, $m_k=2k-1$ for $\theta_k>0$ and $m_k=2k$ for $\theta_k<0$, which are the two members of eigenvector $k$ on opposite sides of the central member $0$. The two sides of $\theta_k=0$ thus have independent slopes, while a symmetric approximation uses their average on both sides. We choose to keep them separate, since for some of the PDF sets that we consider, the two members of an eigenvector are not equally far from the central member. The prediction then changes by different amounts on the two sides, which separate slopes can describe already in the linear approximation. For sets with only one member per eigenvector, the dependence on $\theta_k$ is linear.

For the FF, the directions have to be constructed first, since SKM18 provides no error sets. We start from a toy set of 100 replicas of the charm-to-$D^{*+}$ FF. At the starting scale $\mu_{Fr}^2=18.5\,\mathrm{GeV}^2$, this FF is parametrized as~\cite{Soleymaninia:2017xhc}
\begin{equation}
    D(z) = N z^{-(1+\alpha^2)}(1-z)^\beta e^{-\alpha^2/z}\,.
\end{equation}
The normalization $N$ is fixed in the SKM18 fit and is therefore not varied, while $\alpha$ and $\beta$ are drawn from a two-dimensional Gaussian distribution centered on their SKM18 values, with the SKM18 uncertainties as widths and a correlation coefficient of $-0.9$. The correlation is not published, so we choose it such that the replicas reproduce the published uncertainty band, which uncorrelated parameters would overestimate.

A singular value decomposition of $zD(z)$ across the replicas at the starting scale then gives the directions, as in the construction of Hessian representations of MC PDF sets~\cite{Carrazza:2015aoa}. Since only $\alpha$ and $\beta$ are varied, two directions capture more than 99.9\% of the variance of the replicas. In the fit, the FF and the predictions are therefore
\begin{equation}
\label{eq:ff_directions}
    D(z) = D^{(0)}(z) + \phi_1 E_1(z) + \phi_2 E_2(z)\,, \qquad T(\vec{\theta},\vec{\phi}) = T(\vec{\theta}) + \phi_1 B_1 + \phi_2 B_2\,,
\end{equation}
where $D^{(0)}$ is the SKM18 FF, $E_1$ and $E_2$ are these two directions, $\phi_l=\pm1$ corresponds to one standard deviation of the replicas along $E_l$, and $B_l$ is the change of the prediction per unit of $\phi_l$. Before the fit, the FF uncertainty of a prediction is thus $\sqrt{B_1^2+B_2^2}$. The $B_l$ are computed with the central member of each PDF set. The product of a PDF shift and an FF shift is thus neglected, which is consistent with the linear treatment of the parameters. It is a second-order effect and small compared with the uncertainties of the fit.

For $\phi_1>0$, $zD(z)$ increases at every $z$, so the first direction mainly changes the overall size of the FF. For $\phi_2>0$, $zD(z)$ increases at small $z$ and decreases at large $z$, so the second direction mainly changes the shape of the FF. In the following, we refer to $\phi_1$ as the `normalization' and to $\phi_2$ as the `tilt' of the FF. Each meson species has its own pair of parameters. We assume that the two directions change the $D^\pm$ predictions by the same relative amount in each bin as the $D^{*\pm}$ predictions.

All parameters are determined by minimizing
\begin{equation}
\label{eq:chi2_profiling}
    \chi^2(\vec{\theta},\vec{\phi}) = \sum_{ij} \big(D_i - T_i(\vec{\theta},\vec{\phi})\big)\,C^{-1}_{ij}\,\big(D_j - T_j(\vec{\theta},\vec{\phi})\big) + \sum_k t_k^2\,\theta_k^2 + \sum_l \phi_l^2\,,
\end{equation}
where $D_i$ are the data, $T_i$ the predictions of Eq.~\eqref{eq:ff_directions} and $t_k$ the tolerance of eigenvector $k$, and where $l$ runs over the FF parameters of both meson species. The last two terms are penalty terms, which stand for the data of the original PDF and FF fits. Moving the PDFs to an eigenvector member ($\theta_k=\pm1$) costs $t_k^2$, and moving the FF by one standard deviation ($\phi_l=\pm1$) costs one. For MSHT20, the $t_k$ are the dynamic tolerances $t_k^\pm$ of the set, which depend on the eigenvector and on the sign of $\theta_k$~\cite{Bailey:2020ooq}. For CT18A and CT25, we use the global tolerance of the CT fits, $\Delta\chi^2=100$ at 90\% CL~\cite{Hou:2019efy}, which for members at 68\% CL corresponds to $t_k^2=100/1.645^2\approx37$. For CT25, whose error members are defined with a dynamic tolerance~\cite{Ablat:2026tfn}, this value is an assumption. All other sets are profiled with $t_k=1$. The model and parametrization variations of ATLASpdf21 introduced in Section~\ref{sec:pdf_ff_unc} are not profiled. Instead, the shifts of the predictions under these variations are collected in a covariance matrix $C_{\mathrm{var}}$, which is added to $C$ in Eq.~\eqref{eq:chi2_profiling}. For CT18A, whose members are given at 90\% CL, the differences between the members and the central member are first rescaled to 68\% CL, as in Section~\ref{sec:pdf_ff_unc}, so that $\theta_k=\pm1$ is a shift at 68\% CL for every set.

As explained in Section~\ref{sec:alphas}, $\alpha_s(m_Z)=0.118$ is kept fixed. The scales are not fitted either. Instead, each fit is repeated at each of the 15 scale choices of Section~\ref{sec:pdf_ff_unc}, and the range of the results is taken as their scale uncertainty.

After the fit, two kinds of uncertainties are needed. The first is the uncertainty of a single parameter, i.e., of a $\theta_k$ or a $\phi_l$, which is determined from a scan of $\chi^2$. The parameter is fixed to a series of values around its best-fit value, and at each of them, $\chi^2$ is minimized again with respect to all other parameters. We denote the difference between this conditional minimum and the global minimum by $\Delta\chi^2$. The uncertainty of the parameter is the interval around its best-fit value in which $\Delta\chi^2<t_k^2$ for a PDF parameter and $\Delta\chi^2<1$ for an FF parameter.

The second is the uncertainty of the profiled PDFs and FFs, and of any quantity $X$ computed from them. It follows from the covariance matrix $V$ of all PDF and FF parameters, which includes the correlations between the two,
\begin{equation}
\label{eq:postfit_unc}
    (\Delta X)^2 = \vec{g}^{\,T}\, V\, \vec{g}\,,
\end{equation}
where $\vec{g}$ contains the shifts of $X$ along the PDF eigenvectors and the FF directions, as used for the uncertainty before the fit. The matrix $V$ is obtained from the curvature of $\chi^2$ at its global minimum and is normalized such that it is the unit matrix before the fit, which for MSHT20, CT18A and CT25 means rescaling the PDF parameters by their tolerances.

Table~\ref{tab:profiling_ff} lists the values of $\chi^2$ before and after the fits, together with those of fits in which only the PDFs are profiled. The values before the fit are those of Eq.~\eqref{eq:chi2_profiling} at $\vec{\theta}=\vec{\phi}=0$, i.e., for the central member of each PDF set and the central FF, without the PDF and FF uncertainties. The values after the fit are the minima of Eq.~\eqref{eq:chi2_profiling} and include the penalty terms through which the PDF and FF uncertainties enter.

Before the fit, the tension lies mainly in the normalized $|\eta(\ell)|$ distributions. As seen in Fig.~\ref{fig:sets_eta_norm}, the data have more events at large $|\eta(\ell)|$ than any of the PDF sets predicts. The normalized $p_T(D)$ distributions of Fig.~\ref{fig:sets_pt_norm}, in contrast, are already well described by all sets. The $\chi^2$ of their 16 independent bins alone is about 5 for every set. A value this low suggests that the uncertainties of these distributions, which are dominated by systematic uncertainties that do not cancel in the normalization~\cite{ATLAS:2023ibp}, are conservative. The values in Table~\ref{tab:profiling_ff} are larger because each of the three fits also includes the charge ratios, for which NNPDF4.0 lies furthest from the data (Fig.~\ref{fig:sets_rc}).

\begin{table}[tbp]
  \centering
  \footnotesize
  \setlength{\tabcolsep}{4pt}
  \begin{tabular}{@{}lccccccccc@{}}
    \toprule
     & \multicolumn{3}{c}{normalized $|\eta(\ell)|$ and $R^{\pm}_c$} & \multicolumn{3}{c}{normalized $p_T(D)$ and $R^{\pm}_c$} & \multicolumn{3}{c}{both} \\
     & \multicolumn{3}{c}{18 degrees of freedom} & \multicolumn{3}{c}{18 degrees of freedom} & \multicolumn{3}{c}{34 degrees of freedom} \\
    \cmidrule(lr){2-4}\cmidrule(lr){5-7}\cmidrule(l){8-10}
    PDF set & before & PDF & PDF + FF & before & PDF & PDF + FF & before & PDF & PDF + FF \\
    \midrule
    MSHT20 & 32.09 & 27.88 & 27.86 & 8.47 & 8.03 & 7.91 & 36.87 & 32.67 & 32.58 \\
    ATLASpdf21 & 29.63 & 19.21 & 19.20 & 5.91 & 5.89 & 5.77 & 34.50 & 24.43 & 24.32 \\
    ABMP16 & 24.65 & 21.73 & 21.71 & 6.04 & 6.04 & 5.93 & 29.87 & 27.00 & 26.92 \\
    CT18A & 37.97 & 33.20 & 33.17 & 6.29 & 6.29 & 6.18 & 43.20 & 38.54 & 38.46 \\
    CT25 & 39.18 & 34.42 & 34.39 & 6.35 & 6.35 & 6.23 & 44.57 & 39.77 & 39.66 \\
    NNPDF3.1 & 42.18 & 17.80 & 17.80 & 9.39 & 6.17 & 6.06 & 47.10 & 23.29 & 23.13 \\
    NNPDF4.0 & 32.98 & 18.75 & 18.74 & 21.89 & 8.82 & 8.70 & 38.55 & 24.08 & 23.97 \\
    \bottomrule
  \end{tabular}
  \caption{$\chi^2$ of the ATLAS data before and after profiling, with the PDFs alone and with the PDFs and the FF simultaneously, for three data choices. For NNPDF3.1 and NNPDF4.0, the Hessian versions of the sets are profiled.}
  \label{tab:profiling_ff}
\end{table}

Profiling the PDFs with the normalized $|\eta(\ell)|$ distributions and $R_c$ improves the agreement for every set, but by very different amounts. The largest reduction in $\chi^2$ is observed for NNPDF3.1, from 42 to about 18, followed by NNPDF4.0 and ATLASpdf21 with reductions of about 14 and 10 units, respectively. For the remaining four sets, the reduction is only a few units. How much a set improves depends on its initial tension with the data and on how far its PDFs can move, which is set by their uncertainties and tolerances. The PDF uncertainties of ABMP16 are small (Fig.~\ref{fig:sets_eta_norm}), so its predictions can hardly move. Those of MSHT20, CT18A and CT25 are larger, but their tolerances make every shift expensive. NNPDF3.1, whose uncertainties are similar to those of MSHT20, is profiled with $t_k=1$ and improves the most.
Profiling the FF as well lowers $\chi^2$ by less than $0.3$ in every fit, so the improvement comes almost entirely from the PDFs.

\begin{figure}[tbp]
    \centering
    \includegraphics[width=1.\textwidth]{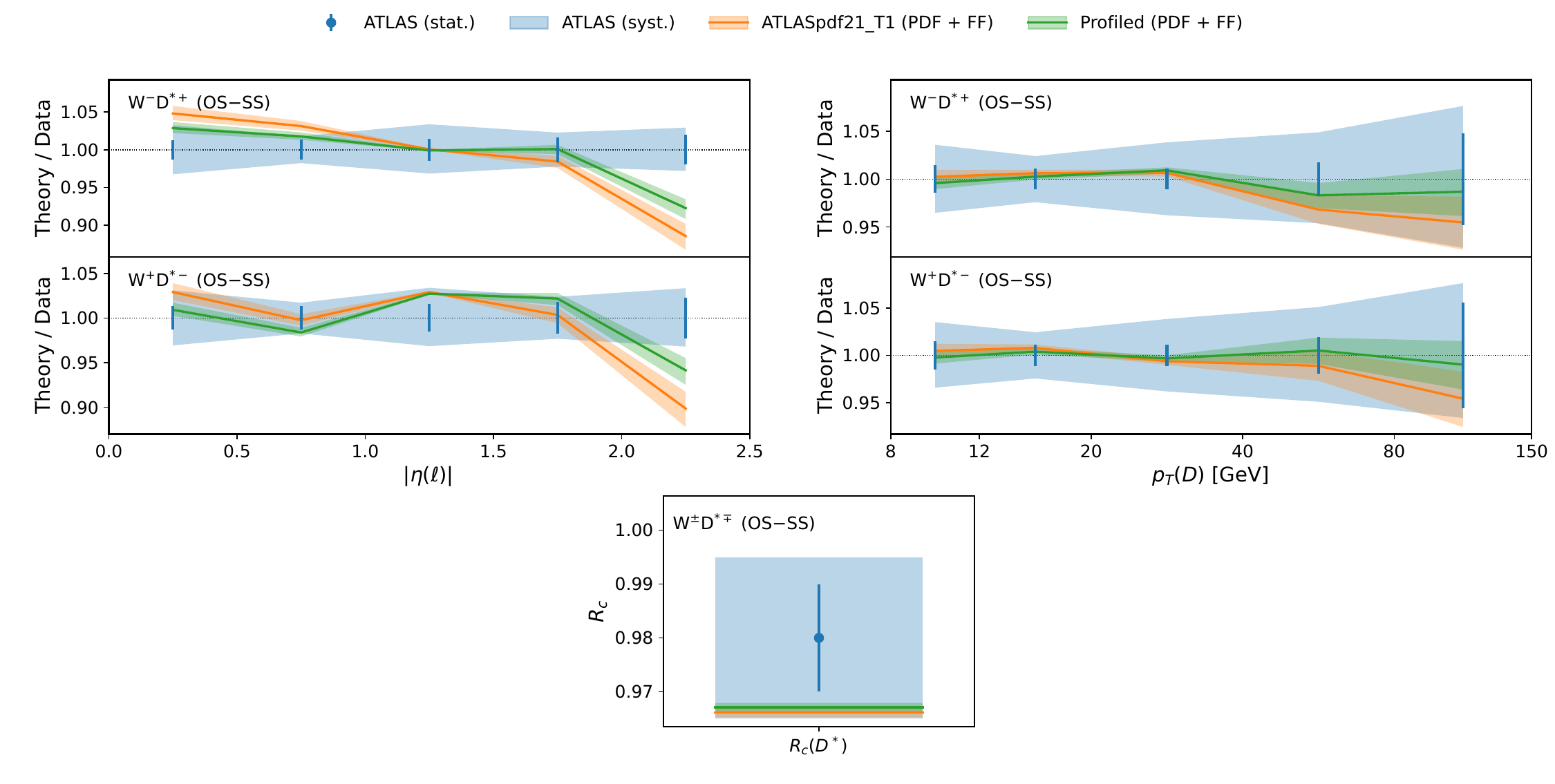}%
    \caption{Prediction-to-data ratios for the normalized $|\eta(\ell)|$ (left) and $p_T(D)$ (right) distributions of the two $D^{*\pm}$ channels, and $R_c$ (bottom), before and after the PDF + FF fit to both distributions with \texttt{ATLASpdf21\_T1}.}
    \label{fig:profiling:data_atlaspdf21}
\end{figure}

\begin{figure}[tbp]
    \centering
    \includegraphics[width=1.\textwidth]{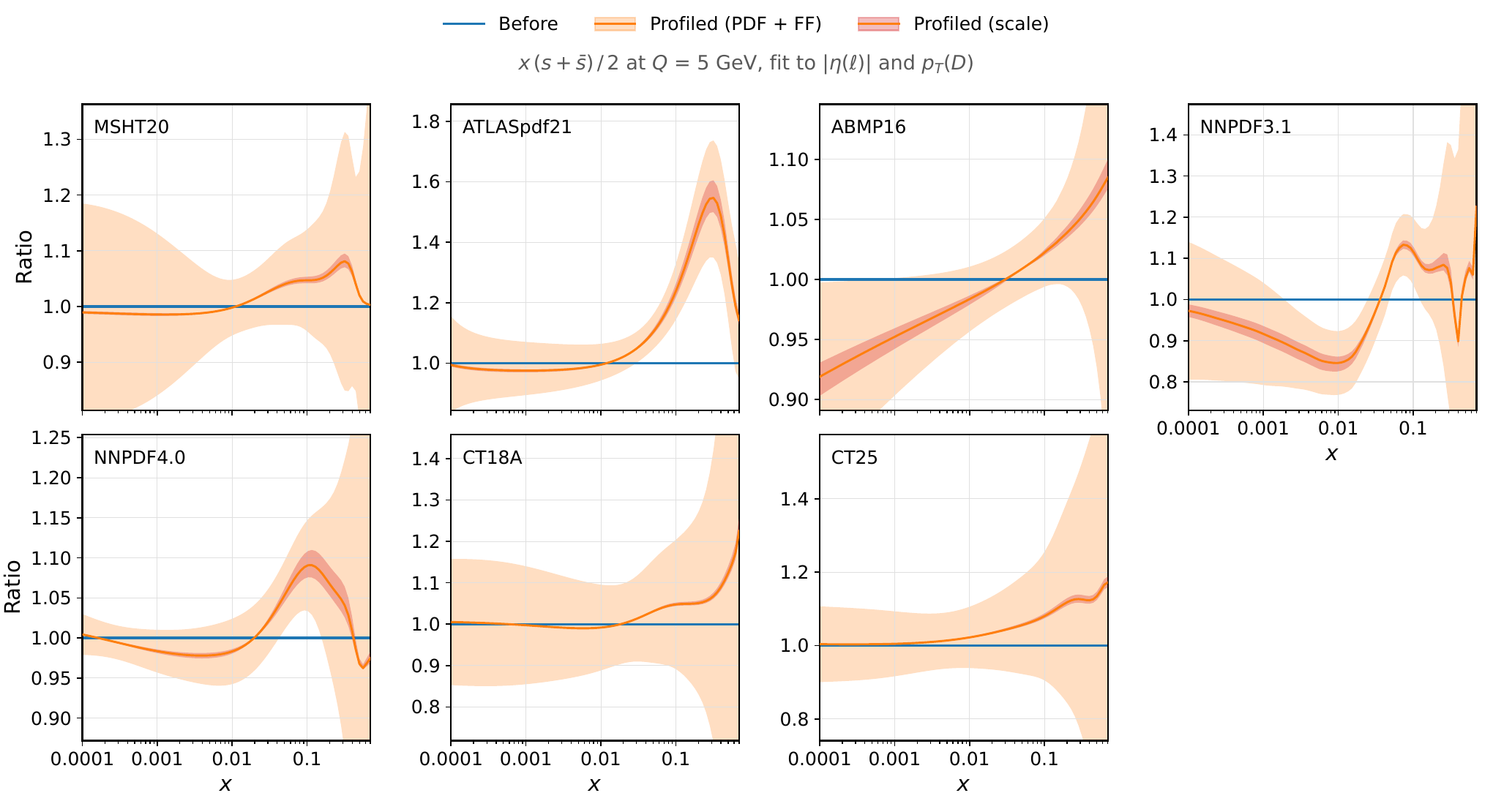}%
    \caption{Strange sea $x(s+\bar{s})/2$ at $Q = 5\,\mathrm{GeV}$ after the PDF + FF fit to $|\eta(\ell)|$ and $p_T(D)$, divided by the unprofiled PDF set. The light band shows the PDF uncertainty after the fit and the dark band shows the 15-point scale uncertainty.}
    \label{fig:profiling:strange_sea}
\end{figure}

Fig.~\ref{fig:profiling:data_atlaspdf21} compares the predictions before and after the fit with the data, using ATLASpdf21 as an example. The fit reduces the tension at large $|\eta(\ell)|$ in the way anticipated in Section~\ref{sec:pdfs}, by making the strange sea harder, i.e., by increasing it at $x\approx 0.05$--$0.1$. Fig.~\ref{fig:profiling:strange_sea} shows that this happens for every PDF set, and that the scale uncertainty of the profiled strange sea is much smaller than its PDF uncertainty.


\begin{figure}[tbp]
    \centering
    \includegraphics[width=0.75\textwidth]{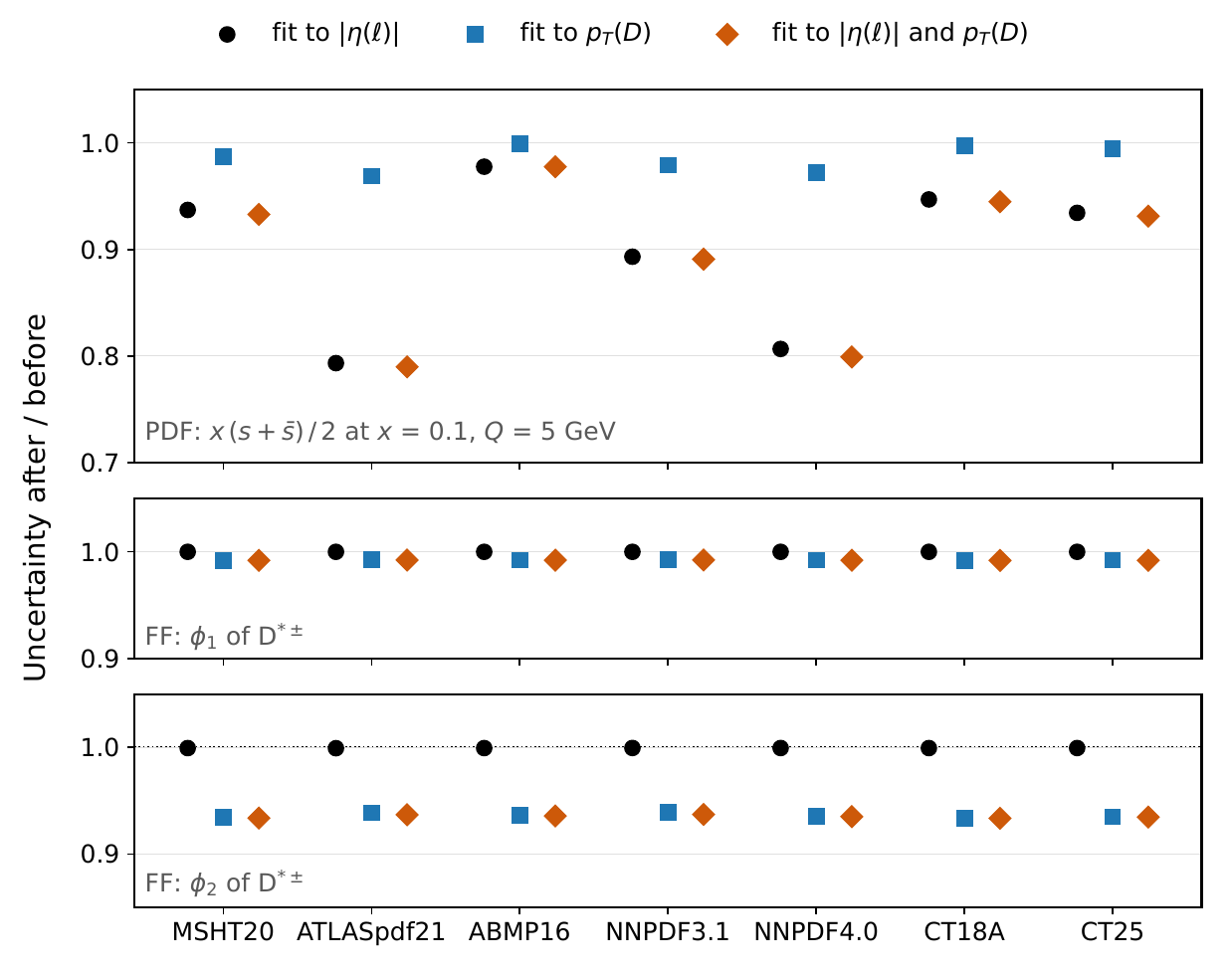}%
    \caption{Uncertainty after the PDF + FF fits divided by the uncertainty before, for each PDF set and data choice: the strange sea $x(s+\bar{s})/2$ at $x = 0.1$ and $Q = 5\,\mathrm{GeV}$ (top) and the FF parameters $\phi_1$ and $\phi_2$ of $D^{*\pm}$.}
    \label{fig:profiling:constraints}
\end{figure}

Fig.~\ref{fig:profiling:constraints} shows how much the fits reduce the uncertainties of the strange sea and of the FF parameters. Plotted is the uncertainty after the fit divided by the uncertainty before, so a value of one means that the data add no constraint. The $|\eta(\ell)|$ data constrain only the PDFs. They reduce the uncertainty of the strange sea at $x=0.1$ by about 20\% for ATLASpdf21 and NNPDF4.0 and by about 10\% for NNPDF3.1, but by less than 7\% for the other four sets, and they leave the uncertainties of both FF parameters unchanged. The $p_T(D)$ data constrain both the PDFs and the FF, but only weakly. They reduce the uncertainty of the tilt by about 6\% and that of the strange sea by at most 3\%. The normalization is hardly constrained at all, as expected, since its effect largely cancels in the normalized distributions.

\begin{figure}[tbp]
    \centering
    \includegraphics[width=1.\textwidth]{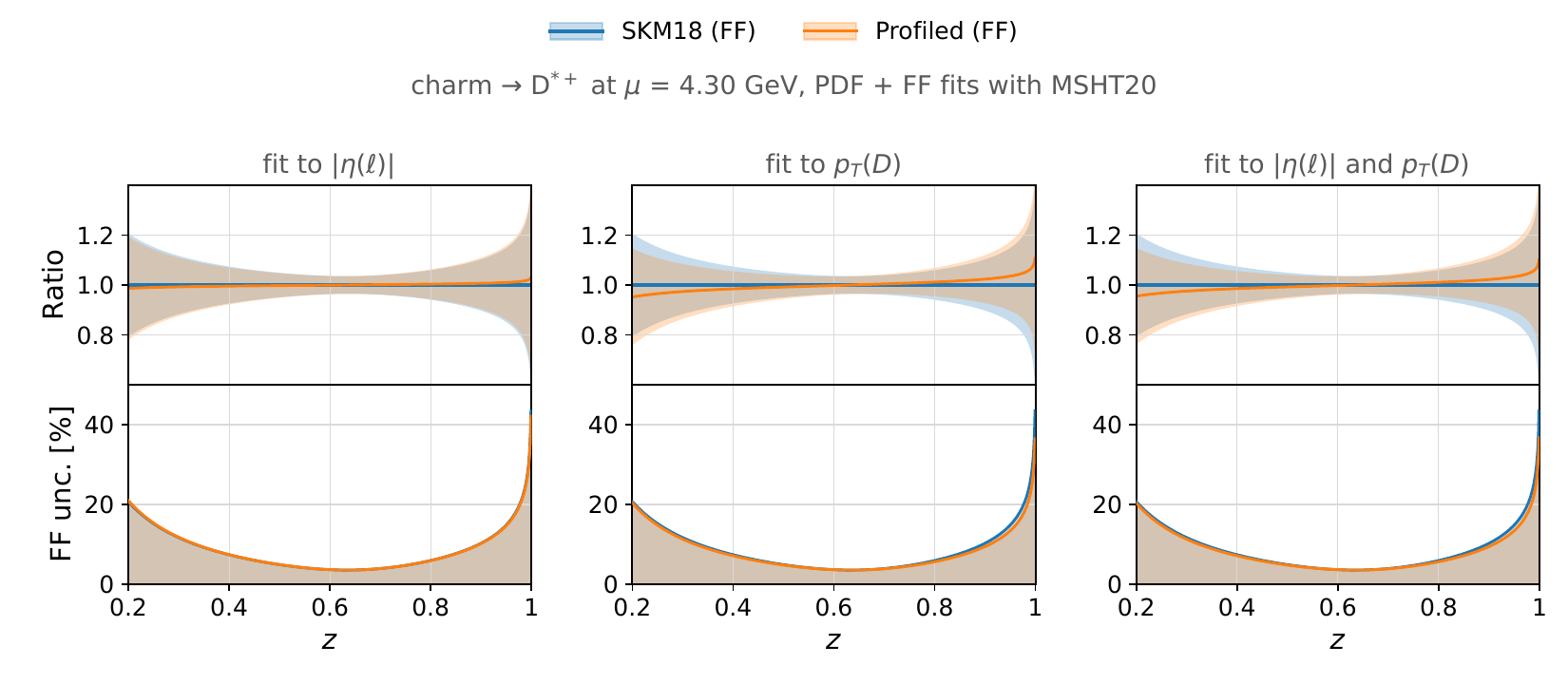}%
    \caption{The charm-to-$D^{*+}$ FF at $\mu = 4.3\,\mathrm{GeV}$ after the PDF + FF fits with \texttt{MSHT20nnlo\_as118}, divided by the FF before the fit (SKM18), and the relative FF uncertainty before and after the fit, one column per data choice.}
    \label{fig:profiling:ff_msht20}
\end{figure}

The two distributions are thus complementary. The $|\eta(\ell)|$ data mainly constrain the PDFs, while the $p_T(D)$ data add some sensitivity to the shape of the FF. This sensitivity is small, however, since the shape of SKM18 is already well constrained. The fitted FF is shown relative to SKM18 in Fig.~\ref{fig:profiling:ff_msht20} for MSHT20. The ratio stays close to one, and the FF uncertainty is reduced mainly at the edges of the $z$ range, where the tilt has the largest effect.

\begin{figure}[tbp]
    \centering
    \includegraphics[width=0.75\textwidth]{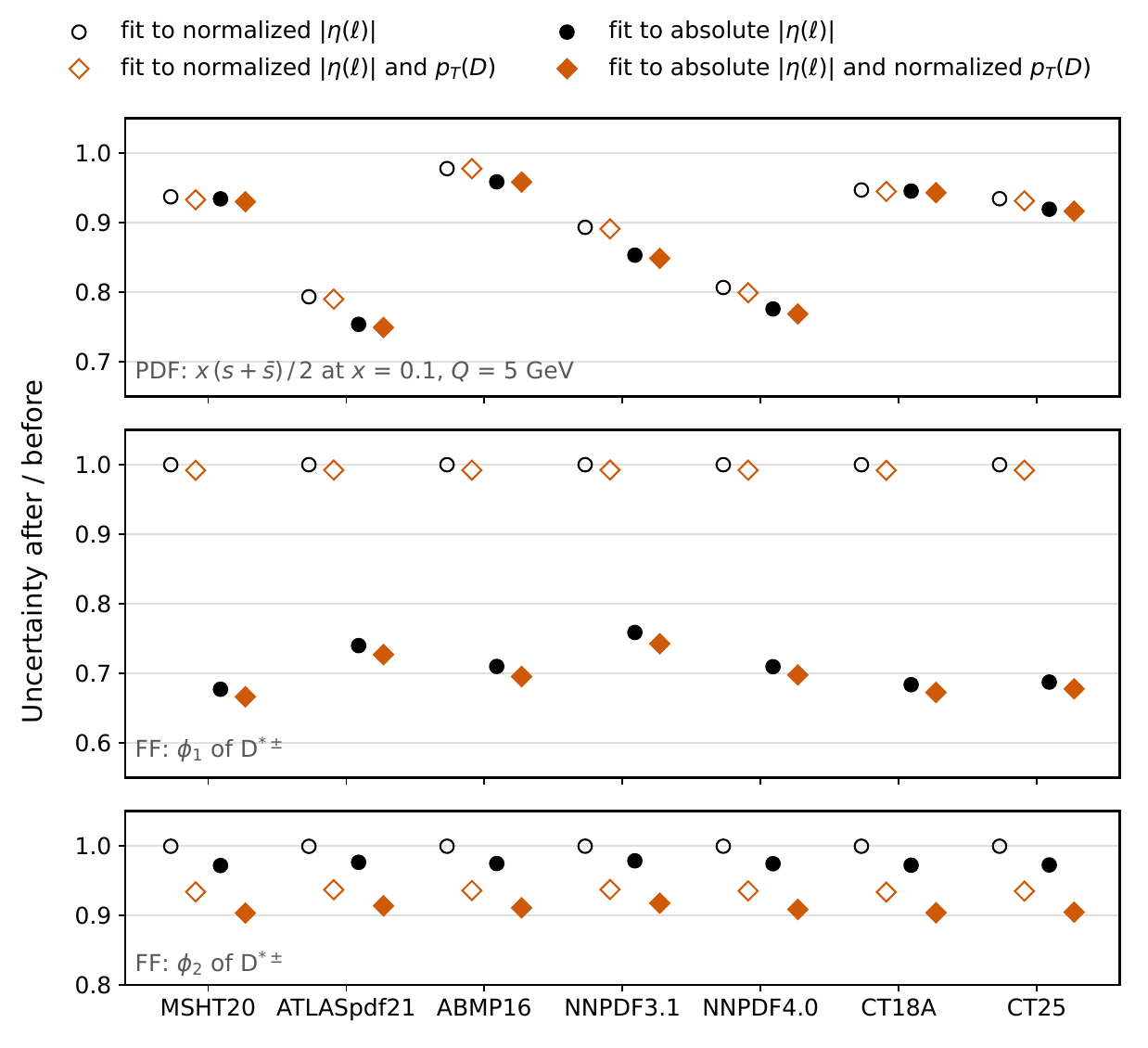}%
    \caption{Uncertainty after the PDF + FF fits divided by the uncertainty before, for each PDF set: the strange sea $x(s+\bar{s})/2$ at $x = 0.1$ and $Q = 5\,\mathrm{GeV}$ (top) and the FF parameters $\phi_1$ and $\phi_2$ of $D^{*\pm}$.}
    \label{fig:profiling:constraints_absolute}
\end{figure}

The normalized distributions hardly depend on the normalization of the FF. This keeps its uncertainty out of the fits, but it also means that these fits cannot constrain it. For that, the absolute cross sections are needed. We therefore repeat the fits with the absolute $|\eta(\ell)|$ distributions, alone and together with the normalized $p_T(D)$ distributions. The results are shown in Fig.~\ref{fig:profiling:constraints_absolute}. The strange-quark PDFs change in a similar way as before, and the tilt is still constrained mainly by the $p_T(D)$ data. However, the fits now also constrain the normalization $\phi_1$.

How this information is shared between the PDFs and the FF depends on the PDF set. For MSHT20, the absolute fit reduces the uncertainty of the strange sea by about 7\%, which is hardly more than in the normalized fit. That of $\phi_1$, in contrast, is reduced by about 32\% for $D^{*\pm}$. For NNPDF3.1, the reduction for the strange sea grows from about 11\% to about 15\%, while that for $\phi_1$ is about 24\%. The strange-sea uncertainties of the two sets are similar before the fit, so the difference comes from the tolerances. Those of MSHT20 are larger than one and restrict how far its PDFs can move, which leaves more of the information to the FF normalization. CT18A and CT25, which are also profiled with $t_k>1$, behave like MSHT20. The same data therefore constrain the PDFs and the FF differently, depending on how far the PDFs can move in the fit. This illustrates why PDFs and FFs are best fitted simultaneously, and not one of them with the other kept fixed.

\begin{figure}[tbp]
    \centering
    \includegraphics[width=0.75\textwidth]{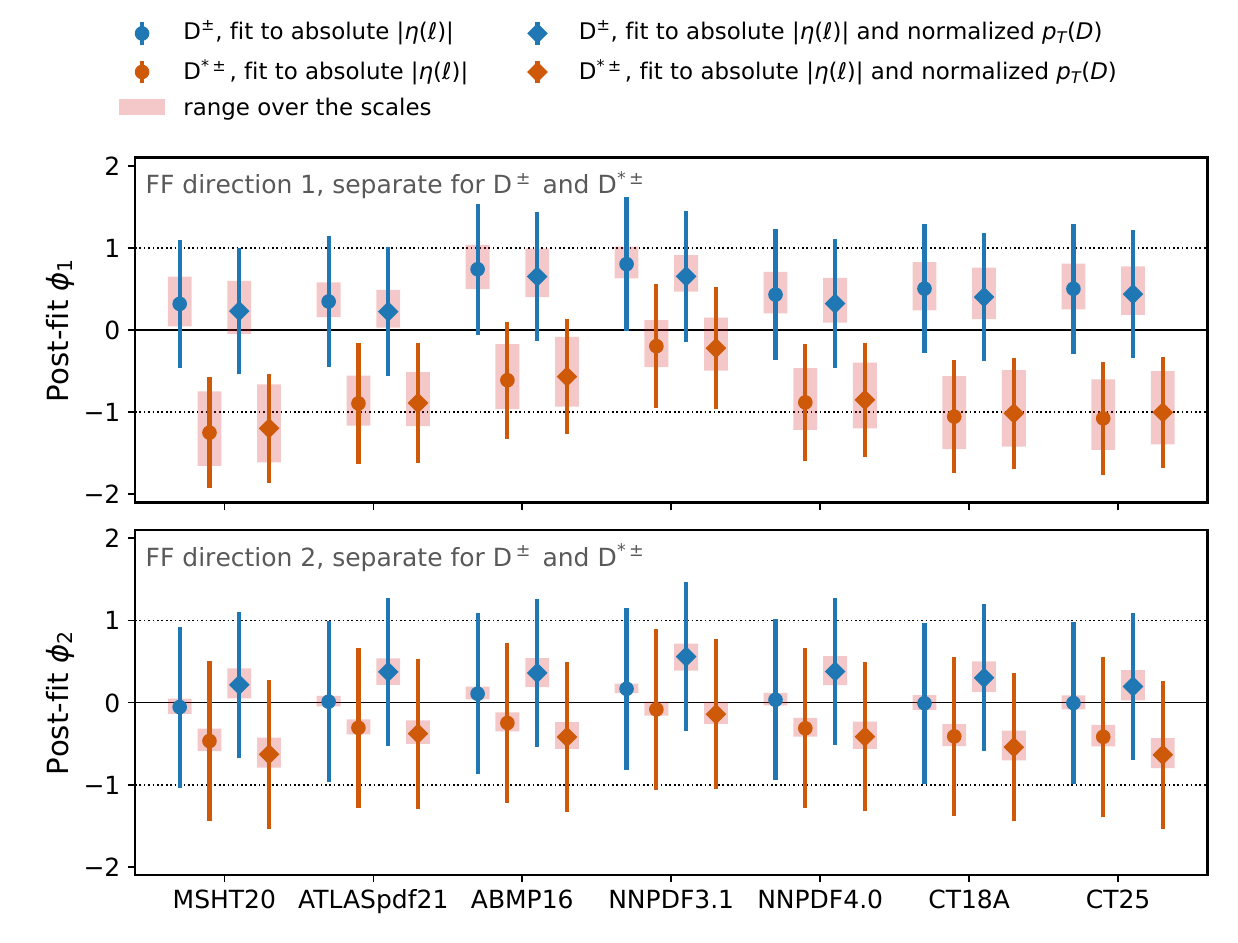}%
    \caption{The FF parameters $\phi_1$ (top) and $\phi_2$ (bottom) after the PDF + FF fits for $D^\pm$ (blue) and $D^{*\pm}$ (orange), for each PDF set, in the fits to the absolute $|\eta(\ell)|$ distribution (circles) and to the absolute $|\eta(\ell)|$ and normalized $p_T(D)$ distributions (diamonds). Bars: post-fit intervals ($\Delta\chi^2 = 1$); boxes: range of the post-fit value over the 15 scale points.}
    \label{fig:profiling:pulls_ff_split_absolute}
\end{figure}

The absolute fits also pull the normalizations of the two meson species in opposite directions. As Fig.~\ref{fig:profiling:pulls_ff_split_absolute} shows, they prefer a higher normalization for $D^\pm$ and a lower one for $D^{*\pm}$ for every PDF set. Each of these pulls is within two standard deviations of zero, so this is no more than a trend. The difference between the two species is in line, however, with measurements of the charm fragmentation fractions at the LHC, in which the $D^{*+}$ fraction is found to be below the $D^+$ one~\cite{ALICE:2023sgl}.

The absolute fits come with two caveats. First, the absolute distributions depend more strongly on the scales than the normalized ones, and the scales are not fitted. The boxes in Fig.~\ref{fig:profiling:pulls_ff_split_absolute} show the resulting spread of the fitted FF parameters. Second, the absolute distributions retain the dependence on $\alpha_s$ seen in Fig.~\ref{fig:alphas_fiducial}, which the data cannot distinguish from the FF normalization. Increasing $\alpha_s(m_Z)$ by $0.001$ raises all $|\eta(\ell)|$ bins by the same relative amount, just as a shift of $\phi_1$ would. With $\alpha_s$ fixed, the constraint on the combination of the two is therefore attributed mostly to $\phi_1$. This can be taken into account by fitting $\alpha_s$ together with the PDFs and the FF. While the grids themselves already support such a fit, what is missing for a consistent fit of this kind are FF sets determined at different values of $\alpha_s$.

\section{Conclusion and Outlook}\label{sec:discussion}

In this work, we have presented a general interface between the NNLO QCD sector-improved residue subtraction scheme implemented in \textsc{Stripper} and the fast interpolation grid library \textsc{PineAPPL}.
This interface enables the construction of fast interpolation grids that simultaneously factorize initial-state parton distribution functions (PDFs), final-state fragmentation functions (FFs), the strong coupling $\alpha_s$, and the independent renormalization, factorization, and fragmentation scales.
We performed closure tests against direct Monte Carlo evaluations, demonstrating the consistency within the statistical uncertainties.

As a first phenomenological application, we have generated and made publicly available NNLO QCD \textsc{PineAPPL} grids for $W^\pm D^{(*)\mp}$ production at the LHC, following the fiducial setup of the ATLAS measurement at $\sqrt{s}=13\,\mathrm{TeV}$.
Using these grids, we have performed a comprehensive study of the PDF, $\alpha_s$, and FF dependence of the fiducial cross sections, charge ratios $R_c$, and differential distributions in $|\eta(\ell)|$ and $p_T(D)$.
Our simultaneous Hessian profiling of PDF sets together with charm FFs highlights the complementarity of the measured observables.
While the normalized $|\eta(\ell)|$ distributions and charge ratios primarily constrain the $x$-dependence and asymmetry of the strange-quark sea, the $p_T(D)$ spectrum provides sensitivity to the shape of the $D^{(*)}$-meson FF.
When absolute cross sections are included, the data also constrain the FF normalization, with the balance of constraints between the strange sea and the FF normalization depending on the PDF set and its tolerances, demonstrating the need for simultaneous PDF and FF determinations.
At the same time, we demonstrate that a fully consistent global fit must also include $\alpha_s$ because the absolute cross sections cannot disentangle shifts in $\alpha_s$ from shifts in the FF normalization.

Crucially, the \textsc{Stripper}-\textsc{PineAPPL} interface developed here is completely general and not restricted to $W+D$ production.
Within the class of identified-hadron processes, it can be applied directly to any process available in \textsc{Stripper}, such as inclusive hadron production, $Z+h$, $\gamma+h$, or heavy-flavor hadron production.
Equally importantly, the same infrastructure applies directly to standard processes without final-state fragmentation, allowing the straightforward generation of NNLO \textsc{PineAPPL} grids for pure PDF and $\alpha_s$ fits across the full suite of LHC processes supported by \textsc{Stripper}, including multi-jet, vector-boson, top-quark, and photon production.
By bridging state-of-the-art NNLO QCD calculations with fast, flexible interpolation grids, this framework enables routine, simultaneous determinations of PDFs, FFs, and $\alpha_s$ at the LHC and future colliders.

\section*{Acknowledgements}
The authors would like to thank Micha\l{} Czakon for reading the manuscript and for helpful comments. T.G. has been supported by STFC consolidated HEP theory grants ST/T000694/1 and ST/X000664/1.
S.Z. has been supported by the Deutsche Forschungsgemeinschaft (DFG) under grant 400140256 -- GRK 2497: \textit{The Physics of the Heaviest Particles at the LHC}. Computations were performed with computing resources granted by RWTH Aachen University under project p0020025.
R.P. is funded by the European Union (ERC, STAPLE, 101222253). Views and opinions expressed are however those of the author(s) only and do not necessarily reflect those of the European Union or the European Research Council. Neither the European Union nor the granting authority can be held responsible for them.
\appendix

\section{Validation}
\label{sec:validation}
We validate the published grids with closure tests. The grids are convolved with the PDF and FF sets of the MC calculation, and the result is compared bin by bin with the direct MC histogram. Because the grids and the direct MC histograms are built from the same event weights, their statistical MC uncertainties are common to both and hence cancel in this comparison. At the central scale, the relative difference therefore measures the interpolation error. At the other scale choices, the direct result still contains the statistical remainder of the orders that were removed from the grids (Section~\ref{sec:pdf_ff_grids}). There, the relative difference also contains this remainder, which is MC noise of the direct result and not an error of the grids. The relative difference is defined as
\begin{equation}
\label{eq:interpolation_error}
    \delta = \frac{\sigma^{\mathrm{grid}}-\sigma^{\mathrm{direct}}}{\sigma^{\mathrm{direct}}}\,,
\end{equation}
where $\sigma^{\mathrm{grid}}$ is the result of the convolution and $\sigma^{\mathrm{direct}}$ the direct MC result in the same bin.

\begin{figure}[tbp]
    \centering
    \includegraphics[width=0.7\textwidth]{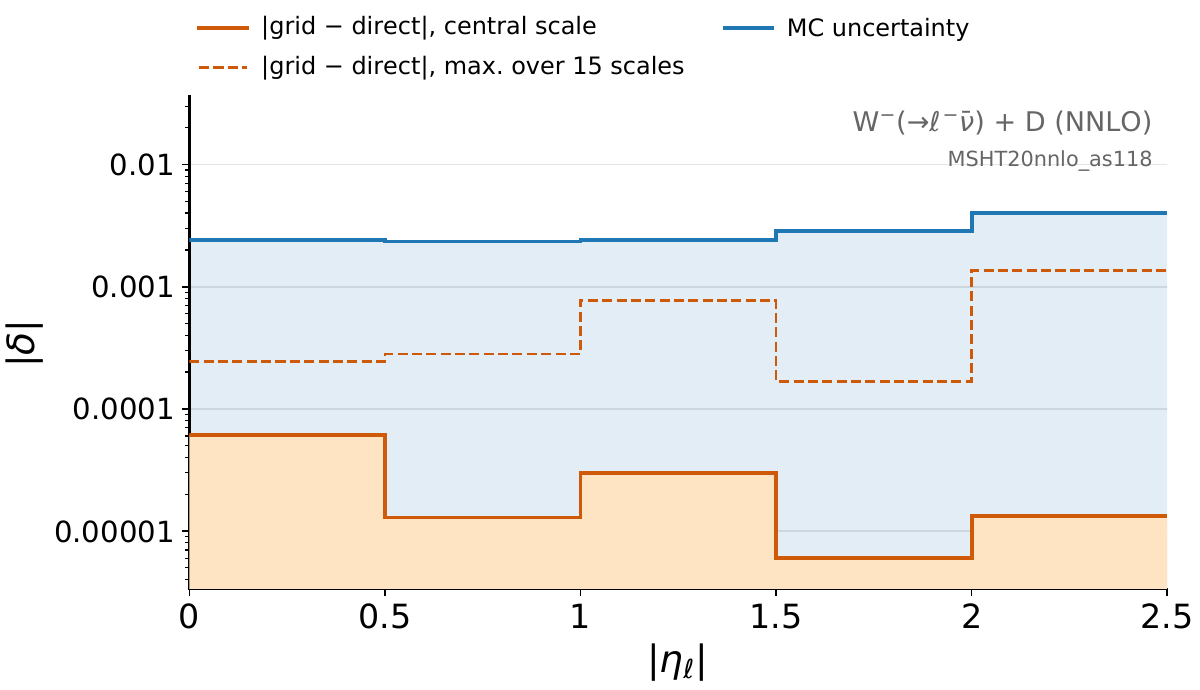}%
    \caption{The interpolation error $|\delta|$ of Eq.~\eqref{eq:interpolation_error} for the NNLO prediction of the $|\eta(\ell)|$ distribution in the $W^-$ channel with MSHT20. The solid orange lines are the error at the central scale, the dashed orange line is the maximum over the 15 scale choices, and the blue line is the relative MC uncertainty of the direct result.}
    \label{fig:closure}
\end{figure}

Fig.~\ref{fig:closure} shows $|\delta|$ for the NNLO prediction of the $|\eta(\ell)|$ distribution in the $W^-$ channel. This is one of the two observables defined in Section~\ref{sec:physics_setup}. At the central scale, $|\delta|$ is below $10^{-4}$ in every bin. The dashed line shows the largest $|\delta|$ over the 15 scale choices that enter the scale variation of Section~\ref{sec:pdf_ff_unc}, which also tests the scale logarithms of Eq.~\eqref{eq:approximated_formula_arbitrary_scales}. For comparison, the MC uncertainty of the NNLO prediction is a few per mille, so $|\delta|$ is at most about a third of it. The interpolation error of the grids is therefore negligible. We performed the same test on all 12 publicly available grids.

\bibliographystyle{JHEPmod}
\bibliography{lit}

\end{document}